\documentclass[aps,prb,preprint,amsmath,amssymb,superscriptaddress,longbibliography]{revtex4-2}

\usepackage{graphicx}
\usepackage{bm}
\usepackage{amssymb}
\usepackage{xcolor}
\usepackage{siunitx}
\usepackage{physics}
\usepackage{booktabs}
\usepackage{url}
\usepackage[version=4]{mhchem} 

\newcommand{\Ang}{\mbox{\AA}}

\renewcommand{\vec}[1]{{\boldsymbol{#1}}}

\newcommand{\dbyd}[3][]{
  \ifthenelse{\equal{#1}{}}{
    \frac{\partial{}\!#2}{\partial{}\!#3}
  }{
    \frac{\partial{}^{#1}\!#2}{\partial{}\!#3^{#1}}
  }
}
\newcommand{\tdbyd}[3][]{
  \ifthenelse{\equal{#1}{}}{
    \frac{\text{d}#2}{\text{d}#3}
  }{
    \frac{\text{d}^{#1}#2}{\text{d}#3^{#1}}
  }
}

\renewcommand{\mod}[1]{\left| #1 \right|} 
 
\newcommand{\brac}[1]{\left( #1 \right)}
\newcommand{\sqbrac}[1]{\left[ #1 \right]}

\newcommand{\angbrac}[1]{\left\langle{}#1\right\rangle{}}

\newcommand{\sumpart}[1]{
  \ifthenelse{\equal{#1}{}}{
    \sum\limits_{i=1}^{N}
  }{
    \sum\limits_{#1=1}^{N}
  }
}
\newcommand{\posr}[0]{\brac{\vec{r}}}

\newcommand{\rhot}[0]{\rho_{\text{t}}}
\newcommand{\taut}[0]{\tau_{\text{t}}}
\newcommand{\rhov}[0]{\rho_{\text{v}}}
\newcommand{\tauv}[0]{\tau_{\text{v}}}
\newcommand{\rhoc}[0]{\rho_{\text{c}}}
\newcommand{\tauc}[0]{\tau_{\text{c}}}

\renewcommand{\bra}[1]{\left< #1 \right|}
\renewcommand{\ket}[1]{\left| #1 \right>}
\newcommand{\half}[0]{\frac{1}{2}}

\makeatletter
\def\joinmat{\raisebox{-1.5pt}{\vbox{\baselineskip0.7\p@ \lineskiplimit\z@
      \kern6\p@\hbox{.}\hbox{.}\hbox{.}\hbox{.}}}\,}
\makeatother

\newcommand{\KE}[1]{\ensuremath{\hat{T}^{\text{#1}}}}
\newcommand{\PE}[1]{\ensuremath{\hat{V}^{\text{#1}}}}

\newcommand{\Ham}[2]{\ensuremath{\hat{H}^{#1}}_{#2}}

\renewcommand{\dd}{\mathrm{d}}

\begin{document}

\title{Density functional perturbation theory for meta-GGA functionals:\\ commensurate and incommensurate perturbations}

\author{Ben Durham}
\email{ben.durham@york.ac.uk}
\affiliation{School of Physics, Engineering and Technology, University of York, Heslington, York YO10 5DD, United Kingdom}
\author{Matt I. J. Probert}
\affiliation{School of Physics, Engineering and Technology, University of York, Heslington, York YO10 5DD, United Kingdom}
\author{Phil J. Hasnip}
\email{phil.hasnip@york.ac.uk}
\affiliation{School of Physics, Engineering and Technology, University of York, Heslington, York YO10 5DD, United Kingdom}

\begin{abstract}
Meta-generalised gradient approximations (meta-GGAs) substantially improve the accuracy of semi-local density functional theory at modest additional cost, but their dependence on the orbital kinetic energy density makes the exchange-correlation potential a non-multiplicative operator and adds a kinetic-energy-density term to the pseudopotential.
Both must be differentiated consistently in density functional perturbation theory (DFPT).
We present a general derivation of the additional terms that meta-GGAs introduce into DFPT for a generic perturbation, covering perturbations that are commensurate with the periodic cell and incommensurate (Bloch-wave) perturbations.
For a plane-wave pseudopotential formulation we give the first-order densities and kinetic energy density, the first-order Hamiltonian, the Sternheimer equation, and the variational and non-variational second-order energy expressions, in a form independent of the particular perturbation; expressions specific to atomic displacements, applied electric fields, and strain are given in the Supplemental Material.
The method, implemented in the \textsc{castep} code, is verified against finite differences with the r2SCAN functional, for the elastic constants, internal-strain tensor and phonons at incommensurate wave-vectors of silicon, and for the zone-centre phonons, Born effective charges and elastic and piezoelectric constants of wurtzite AlN.
Compared with experiment, r2SCAN improves on PBE for the elastic constants of silicon and AlN.
We then apply the method to rhombohedral BaTiO$_3$, including its full phonon dispersion, where r2SCAN gives a structure closer to experiment than PBE, and elastic and dielectric constants in good agreement with an independent r2SCAN calculation.
\end{abstract}

\maketitle

\section{Introduction}\label{sec:intro}

Kohn-Sham density functional theory (DFT) \cite{DFT-HK,DFT-KS} is the workhorse of electronic-structure simulation, and its accuracy is set by the approximation made to the exchange-correlation (XC) functional \cite{Jacobs-ladder}.
Meta-generalised gradient approximations (meta-GGAs) depend on the orbital kinetic energy density $\tau$ in addition to the density $\rho$ and its gradient.
The SCAN functional \cite{SCAN} and its successors (notably rSCAN\cite{RSCAN} and r2SCAN\cite{R2SCAN}, both of which regularise the numerical instabilities of SCAN \cite{SIE_numerics,OEP_BG_numerics,mGGA_ABS_numeric,Johnson_oscillations,Iso-orbital_numerics,Ill-behaved}) improve markedly on the generalised gradient approximation (GGA) for lattice parameters, formation energies and many other ground-state properties, at a cost close to that of a GGA. In finite-displacement calculations of the elastic constants and phonons of the group-IV solids, r2SCAN has been shown to approach the accuracy of hybrid functionals \cite{Haxhijaj2026}.

Many properties of practical interest are responses to a perturbation: phonons, elastic and piezoelectric tensors, the dielectric response and electron-phonon coupling \cite{Baroni2001}.
They can be obtained by finite differences \cite{Phonon_direct_method}, but perturbations incommensurate with the primitive cell, such as a phonon at a general wave-vector $\vec{q}$, then require supercells that grow with the wavelength of the perturbation.
Density functional perturbation theory (DFPT) instead differentiates the Kohn-Sham equations analytically \cite{DFPT_OG,Adiabatic_DFPT_generic,DFPT_var,Gonze_dyn_mat}: by the $2n+1$ theorem \cite{2N+1}, second derivatives follow from the first-order wavefunctions, found by solving a Sternheimer equation, and Bloch's theorem allows a perturbation of any wave-vector to be treated in the primitive cell.
DFPT has been extended to strain \cite{DFPT_Strain,Strains_efield_atoms_DFPT}, metals \cite{DFPT_METALS} and GGAs \cite{DFPT_strain_GGA}, and is implemented in several plane-wave codes, including \textsc{castep} \cite{CASTEP,CASTEP_DFPT}.

Extending DFPT to meta-GGAs is not a routine substitution of a more elaborate functional.
Because $\tau$ is a functional of the orbitals, minimising the energy with respect to the orbitals \cite{Self_consistent_mGGA_orig} gives an XC potential containing a differential operator, $-\tfrac{1}{2}\nabla\cdot V_\tau\nabla$, a generalised Kohn-Sham scheme \cite{gKS_DFT}.
Its first-order response is that of a differential operator whose coefficient responds through $\rho$, $\nabla\rho$ and $\tau$ simultaneously, and for perturbations that deform the cell, the gradient operator itself changes.
Meta-GGA pseudopotentials also contain a kinetic-energy-density term \cite{mGGA_NCPs,mGGAs_USP}, non-linear core corrections require a core kinetic energy density, and the second derivative of the XC energy involves the second derivatives of the functional with respect to all of $\rho$, $\left|\nabla\rho\right|$ and $\tau$.
Phonon and elastic properties with SCAN-family functionals have until recently been computed largely by finite displacements \cite{R2SCAN_phonons,r2SCAN+VWN_struct+phonon}, although other response properties, such as NMR shieldings, have been obtained with meta-GGAs in a plane-wave pseudopotential framework \cite{NMR_shifts_DFPT,mgga_NMR}.

Very recently, Ploumhans, Schmitz and Herbst demonstrated DFPT for meta-GGAs by obtaining the XC second derivatives with algorithmic differentiation (AD) \cite{Ploumhans2026}.
AD avoids deriving and coding the XC response by hand, but it is most naturally used in codes designed around it, rather than in the many established plane-wave codes written in Fortran, C or C++.
Because it does not derive the analytic expressions, it does not set out the terms that an implementation must contain and, to our knowledge, it has not been applied to incommensurate perturbations, which are needed for phonons at arbitrary wave-vector.

Here we give a general derivation of the additional terms that meta-GGAs introduce into DFPT, for a generic perturbation $\lambda$ that is either commensurate with the cell or incommensurate with wave-vector $\vec{q}$, in a plane-wave norm-conserving pseudopotential formulation.
The meta-GGA contributions are given in terms of the first and second partial derivatives of the XC energy density $f^{\mathrm{XC}}$ with respect to $\rho$, $\left|\nabla\rho\right|$ and $\tau$, so that the expressions for a specific perturbation follow by inserting the partial derivatives of the $\rho$ and $\tau$ for that perturbation; these are given for atomic displacements, electric fields, strain and their mixed derivatives in the Supplemental Material.
We verify the formalism, as implemented in \textsc{castep}, against finite differences in silicon and wurtzite AlN with the r2SCAN functional, including phonons at incommensurate wave-vectors, and compare the resulting elastic and piezoelectric constants with experiment and with other methods.
Finally, we apply the method to the rhombohedral ground state of BaTiO$_3$, including its full phonon dispersion.

The paper is organised as follows.
Section~\ref{sec:background-theory} summarises the meta-GGA Kohn-Sham equations in a plane-wave pseudopotential basis, then develops DFPT for commensurate (Sec.~\ref{sec:dfpt}) and incommensurate (Sec.~\ref{sec:incommensurate}) perturbations, and gives the first-order meta-GGA potentials (Sec.~\ref{sec:first-order-mgga}).
Section~\ref{sec:results} gives the computational details, verifies the implementation against finite differences for commensurate and incommensurate perturbations (Sec.~\ref{sec:verif}), compares the r2SCAN responses with experiment and other methods (Sec.~\ref{sec:compare}), and applies the method to BaTiO$_3$ (Sec.~\ref{sec:bto}); Sec.~\ref{conclusions} concludes.

\section{Theory}\label{sec:background-theory}

This section applies DFPT to systems employing meta-GGA functionals.
First we summarise the ground-state energy, with particular reference to the contributions that differ when using meta-GGA functionals; we then follow the usual procedure of perturbation theory to derive expressions for energy derivatives with respect to generic perturbations.

We focus on a plane-wave basis and norm-conserving pseudopotentials, which allows reasonably straightforward notation.
The generalisation to ultrasoft and PAW implementations is not covered here, but we expect the same procedure to apply to those schemes, with additional terms such as the augmentation contribution to the kinetic energy density.
We also only consider the simple case of a non-metallic, spin-degenerate system.
Modifications for metallic systems are straightforward \cite{DFPT_METALS}: they require the response of the occupations to the perturbation, and the corresponding additional terms in $\tau^{(1)}$ follow from those for $\rho^{(1)}$ by replacing wavefunctions with their gradients.
The spin-polarised case is also straightforward, apart from the first-order XC potentials, which are given in the Supplemental Material. We adopt Hartree atomic units in all of the equations shown.

\subsection{Kohn-Sham DFT with meta-GGAs}\label{sec:ks-mgga}

In semi-local Kohn-Sham (KS) DFT, the electronic energy per unit cell of an infinitely periodic system, written in terms of a set of KS states $\ket{\psi_{b\vec{k}}}$, is
\begin{equation}
  E = \sum_{b\vec{k}} w_{\vec{k}} f_{b\vec{k}}\,\ev{\hat{T}+\hat{V}^{\mathrm{ext}}}{\psi_{b\vec{k}}}
      + E^{\text{H}}[\rho] + E^{\mathrm{XC}}[\rhot,\mod{\nabla\rhot},\taut] 
  \label{eq:E_total}
\end{equation}
where $\hat{T}=-\tfrac12\nabla^2$, $\hat{V}^{\mathrm{ext}}$ is the external potential operator, $w_{\vec{k}}$ is the Brillouin-zone (BZ) integration weight for the sampled $\vec{k}$-point, normalised such that they sum to unity, and $f_{b\vec{k}}$ is the occupation of the $b^\mathrm{th}$ band at $\vec{k}$ ($f_{b\vec{k}}=2$ for the spin-degenerate insulators considered here).
$E^{\text{H}}$ is the Hartree energy functional, and $E^{\mathrm{XC}}$ is the meta-GGA exchange-correlation energy functional.

\begin{equation}
  \psi_{b\vec{k}}\posr = \sum_{\vec{G}} c_{b\vec{k}\vec{G}}\,\mathrm{e}^{\mathrm{i}(\vec{k}+\vec{G})\cdot\vec{r}},
\end{equation}
with the states orthonormalised at each $\vec{k}$, $\braket{\psi_{b\vec{k}}}{\psi_{b'\vec{k}}}=\delta_{bb'}$.
Operators such as the gradient act on the full Bloch state, so on the cell-periodic part they take the form $\nabla\to\nabla+\mathrm{i}\vec{k}$.
We keep these shifts explicit throughout, because incommensurate perturbations introduce further phases in the same way.

The charge density and orbital kinetic energy density (KED) of the valence electrons are calculated from the KS states as
\begin{align}
    \rhov\posr & = \Omega^{-1}\sum_{b,\vec{k}}w_{\vec{k}}f_{b\vec{k}}\mod{\psi_{b\vec{k}}\posr}^2, \label{eq:rho_val-define}\\
    \tauv\posr & = \frac{1}{2}\Omega^{-1}\sum_{b,\vec{k}}w_{\vec{k}}f_{b\vec{k}}\mod{\nabla\psi_{b\vec{k}}\posr}^2,
    \label{eq:tau_val-define}
\end{align}
The XC functional is evaluated with the \emph{total} densities, which include the contribution of the pseudised core when the pseudopotential uses non-linear core corrections (NLCC) \cite{NLCCs},
\begin{equation}
  \rhot=\rhov+\rhoc, \qquad \taut=\tauv+\tauc,
  \label{eq:tot_densities}
\end{equation}
where $\rho_{\mathrm{c}}$ and $\tau_{\mathrm{c}}$ are sums of the core contributions from each ion and move rigidly with the ions.
The core kinetic energy density of each species is spherically symmetric and is stored as a radial function in reciprocal space, which is interpolated onto the reciprocal-space grid for each ion, giving the total core kinetic energy density
\begin{equation}
  \tauc\posr = \frac{1}{\Omega}\sum_{I}\sum_{\vec{G}} \tau_{I}(|\vec{G}|)\,\mathrm{e}^{-\mathrm{i}\vec{G}\cdot\vec{R}_I}\,\mathrm{e}^{\mathrm{i}\vec{G}\cdot\vec{r}},
\end{equation}
where $\vec{R}_I$ is the position of ion $I$.

\subsubsection{Meta-GGA XC energy and potential}\label{sec:tau-potentials}
The meta-GGA XC energy is
\begin{equation}
    E^{\mathrm{XC}} = \int_\Omega f^{\mathrm{XC}}\brac{\rhot\posr,\mod{\nabla \rhot\posr},\taut\posr}~\dd^3\vec{r}
    \simeq \frac{\Omega}{N_{\mathrm{p}}}\sum_i^{N_{\mathrm{p}}} f^{\mathrm{XC}}\brac{\rhot\brac{\vec{r}_i},\mod{\nabla \rhot\brac{\vec{r}_i}},\taut\brac{\vec{r}_i}},
    \label{eq:XC_mgga_energy_sum}
\end{equation}
where in practice the integral is evaluated as a sum over the $N_{\mathrm{p}}$ points of the real-space FFT grid.

The introduction of $\tau$ means that $E^{\mathrm{XC}}$ has no unique density functional derivative that is a multiplicative potential.
Following the generalised Kohn-Sham route \cite{Self_consistent_mGGA_orig,gKS_DFT,SCF_vs_OEP_mGGA}, we instead vary $E$ with respect to the orbitals.
Using $\delta\rho/\delta\psi^*=w_{\vec{k}}f_{b\vec{k}}\psi$ and $\delta\tau/\delta\psi^*=-\tfrac12 w_{\vec{k}}f_{b\vec{k}}\nabla\!\cdot\!(\nabla\psi)$, the XC contribution to the Hamiltonian is the operator
\begin{equation}
    \PE{XC}\posr = V^{\mathrm{XC}}_{\rho}\posr - \half \nabla \cdot\brac{V^{\mathrm{XC}}_{\tau} \posr \nabla}.
    \label{eq:XC_mGGA_pot}
\end{equation}
where we have defined two local potentials which are convenient to work with,
\begin{align}
    V^{\mathrm{XC}}_{\rho}\posr & = \frac{\partial f^{\mathrm{XC}}}{\partial \rhot}
    - \nabla_\nu \brac{ \frac{\partial f^{\mathrm{XC}}}{\partial \mod{\nabla \rhot}} \frac{\nabla^\nu \rhot }{\mod{\nabla \rhot}} },
    \label{eq:mgga_pot_sep_den} \\
    V^{\mathrm{XC}}_{\tau}\posr & = \frac{\partial f^{\mathrm{XC}}}{\partial \taut},
    \label{eq:mgga_pot_sep_tau}
\end{align}
Here, and throughout, repeated Cartesian indices $\nu,\zeta$ are summed.
Equation~\eqref{eq:XC_mGGA_pot} is for the non-spin-polarised case.

\subsubsection{Pseudopotential contributions}
\textsc{castep} can generate norm-conserving pseudopotentials with meta-GGA functionals of the Kleinman-Bylander form \cite{Kleinman_and_Bylander}. In addition to constructing a core kinetic energy density in the same manner as the core electron density \cite{mGGAs_USP}, the $V_\tau^{\mathrm{XC}}$ of the reference atom is ``pseudised'' and gives an additional term in the external operator,
\begin{equation}
  \hat{V}^{\mathrm{ext}} = V^{\mathrm{loc}}\posr + \hat{V}^{\mathrm{nl}} - \tfrac12\nabla\cdot V_\tau^{\mathrm{ext}}\posr\nabla,
  \label{eq:Vext_mgga}
\end{equation}
where $V^{\mathrm{loc}}$ and $\hat{V}^{\mathrm{nl}}$ are the usual local and non-local potential operators, only now generated from a reference atomic configuration computed with a meta-GGA functional.
The final term in Eq.~\eqref{eq:Vext_mgga} is a further differential operator, whose local potential $V_\tau^{\mathrm{ext}}\posr$ is constructed in the same way as $\tauc$,
\begin{equation}
  V_\tau^{\mathrm{ext}}\posr = \frac{1}{\Omega}\sum_{I}\sum_{\vec{G}} v_{\tau,I}(|\vec{G}|)\,\mathrm{e}^{-\mathrm{i}\vec{G}\cdot\vec{R}_I}\,\mathrm{e}^{\mathrm{i}\vec{G}\cdot\vec{r}},
\end{equation}
where $v_{\tau,I}(|\vec{G}|)$ is spherically symmetric and stored on a radial reciprocal-space grid.
The energy of the external $\tau$ term reduces to a real-space integral,
\begin{equation}
  E_\tau^{\mathrm{ext}}=\int_\Omega V_\tau^{\mathrm{ext}}\posr\,\tau\posr\,\mathrm{d}^3r .
  \label{eq:ext_pot_tau_E0}
\end{equation}
Since $V_\tau^{\mathrm{ext}}$ and $V_\tau^{\mathrm{XC}}$ multiply the same operator, we define their sum,
\begin{equation}
  \mathcal{V}_\tau\posr = V_\tau^{\mathrm{ext}}\posr + V_\tau^{\mathrm{XC}}\posr,
\end{equation}
and the Kohn-Sham Hamiltonian becomes
\begin{equation}
  \hat{H} = \hat{T} + V^{\mathrm{loc}} + \hat{V}^{\mathrm{nl}} + V_{\mathrm{H}} + V_\rho^{\mathrm{XC}} - \tfrac12\nabla\cdot\mathcal{V}_\tau\nabla.
  \label{eq:H_KS}
\end{equation}
The KS states are found by iteratively solving the KS equations \cite{DFT-KS}, $\Ham{}{}\ket{\psi_{b\vec{k}}}=\epsilon_{b\vec{k}}\ket{\psi_{b\vec{k}}}$ to minimise the electronic energy expression given in Eq.~\eqref{eq:E_total}.

\subsection{Density functional perturbation theory}\label{sec:dfpt}

Let the Hamiltonian depend on a perturbation parameter $\lambda$.
Any quantity $X$ is expanded as $X(\lambda)=X^{(0)}+\lambda X^{(1)}+\lambda^2 X^{(2)}+\dots$, with $X^{(n)}=\frac{1}{n!}\frac{\mathrm{d}^nX}{\mathrm{d}\lambda^n}$ being the \emph{total} derivative, including the response of the states.
We distinguish this from the \emph{partial} derivative $\partial_\lambda X=\frac{\partial X}{\partial \lambda}$, taken at fixed Kohn-Sham states, which captures only how $X$ depends on $\lambda$ directly.
Many useful material properties can be expressed as derivatives of the total energy with respect to these perturbable parameters, for instance, the forces are the first derivative with respect to ionic position, the interatomic force constants are second derivatives from which the phonon modes can be determined.
The ion-ion contribution to these derivatives is independent of the electronic structure and of the XC functional, so we consider only the electronic energy $E^{\text{el}}$ of Eq.~\eqref{eq:E_total} and its derivatives.

In the main text we consider generic perturbations that do not deform the cell.
Perturbations that change the shape or volume of the cell, i.e., strains, are treated using the metric-tensor (reduced-coordinate) formulation \cite{DFPT_Strain,DFPT_strain_GGA}; the additional terms that this introduces for meta-GGAs, arising from derivatives of the cell volume and of the gradient operator, are given in the Supplemental Material, together with the partial derivatives for atomic displacements and electric fields, and we do not note them separately below.

\subsubsection{Sternheimer equation and second-order energies}
Substituting the expansions into the KS equation and collecting powers of $\lambda$ gives, at first order, the Sternheimer equation
\begin{equation}
    \brac{\Ham{\brac{0}}{\vec{k}} - \epsilon_{b\vec{k}}^{\brac{0}}}\ket{\psi_{b\vec{k}}^{\brac{1}}} = -\brac{\Ham{\brac{1}}{\vec{k}} - \epsilon_{b\vec{k}}^{\brac{1}}}\ket{\psi_{b\vec{k}}^{\brac{0}}},
    \label{eq:Sternheimer_eq_com}
\end{equation}
with $\epsilon_{b\vec{k}}^{\brac{1}}=\angbrac{\psi_{b\vec{k}}^{\brac{0}}|\Ham{\brac{1}}{}|\psi_{b\vec{k}}^{\brac{0}}}$, where $\Ham{\brac{1}}{}=\dd\Ham{}{}/\dd\lambda$ is the \emph{total} first-order Hamiltonian. 
Expanding the orthonormality constraint gives constraints on the first-order wavefunctions, which are satisfied by choosing $\braket{\psi_{i}^{\brac{0}}}{\psi_{j}^{\brac{1}}}=0$ for occupied states $i,j$.
Only the component of $\ket{\psi_{b\vec{k}}^{\brac{1}}}$ outside the occupied subspace is then non-zero, and we solve the projected equation
\begin{equation}
    P_c\brac{\Ham{\brac{0}}{} - \epsilon_{b\vec{k}}^{\brac{0}}}P_c\ket{\psi_{b\vec{k}}^{\brac{1}}} = -P_c\Ham{\brac{1}}{}\ket{\psi_{b\vec{k}}^{\brac{0}}},
    \qquad
    P_c = \mathbb{1} - \sum_{l}^{\text{occ}}\ket{\psi_l^{\brac{0}}}\bra{\psi_l^{\brac{0}}}.
    \label{eq:Sternheimer_proj}
\end{equation}
Since $\Ham{\brac{1}}{}$ depends on the first-order densities, and so on $\ket{\psi_{b\vec{k}}^{\brac{1}}}$, the equation must be solved self-consistently, for example using a Green's function technique \cite{DFPT_OG} or by direct minimisation of the second-order energy \cite{DFPT_var,CASTEP_DFPT}.
For a meta-GGA, $\Ham{\brac{1}}{}$ depends on the first-order $\rho$ and $\tau$, as set out in Sec.~\ref{sec:first-order-mgga}.

Second order derivatives of the electronic energy follow from the first-order wavefunctions alone, a consequence of the $2n+1$ theorem \cite{2N+1}.
Differentiating the Hellmann-Feynman result $\dd E^{\text{el}}/\dd\mu=\partial E^{\text{el}}/\partial\mu$ for a second perturbation $\mu$ with respect to $\lambda$ gives the non-variational expression, which requires the first-order wavefunctions $\ket{\psi^{\brac{\lambda_1}}_{b\vec{k}}}$ for $\lambda$ only,
\begin{align}
    \frac{\dd^2 E^{\text{el}}}{\dd\lambda \dd\mu} = &
    \sum_{b,\vec{k}}w_{\vec{k}}f_{b\vec{k}}\angbrac{\psi_{b\vec{k}}^{\brac{0}}\bigg|\frac{\partial^{2}}{\partial\lambda\partial\mu}\brac{\KE{}+\PE{ext}}\bigg| \psi_{b\vec{k}}^{\brac{0}} } +
    \sum_{b,\vec{k}}w_{\vec{k}}f_{b\vec{k}}\angbrac{\psi_{b\vec{k}}^{\brac{\lambda_1}}\bigg|\frac{\partial\Ham{}{}}{\partial\mu}\bigg| \psi_{b\vec{k}}^{\brac{0}}} + \mathrm{c.c.} \nonumber\\
    & + \frac{\partial^2E^{\text{H}}}{\partial\lambda\partial\mu}\bigg|_{\rho^{\brac{0}}}
    +  \frac{\partial^2E^{\mathrm{XC}}}{\partial\lambda\partial\mu}\bigg|_{\rho^{\brac{0}},\tau^{\brac{0}}}.
    \label{eq:E2_nonvar_mixed}
\end{align}
where $\mathrm{c.c.}$ denotes the complex conjugate of the preceding term (or, within brackets, of the preceding terms in the bracket), and $\partial\Ham{}{}/\partial\mu$ is the partial derivative of the full Hamiltonian at fixed Kohn-Sham states. Setting $\mu=\lambda$ gives a non-variational expression for diagonal second derivative.
Equation~\eqref{eq:E2_nonvar_mixed} is valid only if the $\ket{\psi^{\brac{1}}_{b\vec{k}}}$ are the correct solutions of Eq.~\eqref{eq:Sternheimer_proj}.
An expression that is stationary with respect to errors in the first-order wavefunctions, and can therefore be minimised to find them, is
\begin{align}
    \frac{\dd^2 E^{\text{el}}}{\dd\lambda^2} = &
    \sum_{b,\vec{k}}w_{\vec{k}}f_{b\vec{k}}\angbrac{\psi_{b\vec{k}}^{\brac{0}}\bigg|\frac{\partial^{2}}{\partial\lambda^2}\brac{\KE{}+\PE{ext}}\bigg| \psi_{b\vec{k}}^{\brac{0}} } \nonumber\\
    &
    + 2\sum_{b,\vec{k}}w_{\vec{k}}f_{b\vec{k}}\angbrac{\psi_{b\vec{k}}^{\brac{1}}\bigg|\brac{\Ham{\brac{0}}{} - \epsilon^{\brac{0}}_{b\vec{k}}}\bigg| \psi_{b\vec{k}}^{\brac{1}} } \nonumber\\
    & + \sum_{b,\vec{k}}w_{\vec{k}}f_{b\vec{k}}\Bigg[\angbrac{\psi_{b\vec{k}}^{\brac{1}}\bigg|\frac{\partial\Ham{}{}}{\partial\lambda}\bigg| \psi_{b\vec{k}}^{\brac{0}}} + \angbrac{\psi_{b\vec{k}}^{\brac{1}}\bigg|\frac{\dd\Ham{}{}}{\dd\lambda}\bigg| \psi_{b\vec{k}}^{\brac{0}}} + \mathrm{c.c.}\Bigg] \nonumber\\
    & + \frac{\partial^2E^{\text{H}}}{\partial\lambda^2}\bigg|_{\rho^{\brac{0}}}
    +  \frac{\partial^2E^{\mathrm{XC}}}{\partial\lambda^2}\bigg|_{\rho^{\brac{0}},\tau^{\brac{0}}}.
    \label{eq:E2_var_general}
\end{align}
Here $\dd\Ham{}{}/\dd\lambda$ is the \emph{total} derivative of the Hamiltonian, which contains the self-consistent response of the Hartree and XC potentials to the first-order densities, whereas $\partial\Ham{}{}/\partial\lambda$ is the partial derivative at fixed Kohn-Sham states.
Each appears once, so that the response of the potentials enters with the weight required for stationarity: at the solution of Eq.~\eqref{eq:Sternheimer_proj} the additional terms cancel and Eq.~\eqref{eq:E2_var_general} reduces to Eq.~\eqref{eq:E2_nonvar_mixed} with $\mu=\lambda$.
For a meta-GGA, the dependence of $\dd\Ham{}{}/\dd\lambda$ on $\rhov^{\brac{1}}$, $\tauv^{\brac{1}}$ and their gradients is the new ingredient (Sec.~\ref{sec:first-order-mgga}).

\subsubsection{First-order densities}
Substituting the expansion of the KS wavefunctions into Eqs.~\eqref{eq:rho_val-define} and \eqref{eq:tau_val-define}, the response of the valence densities to the first-order wavefunctions is
\begin{align}
    \rhov^{\brac{1}}\posr & = \Omega^{-1}\sum_{b,\vec{k}}w_{\vec{k}}f_{b\vec{k}}\sqbrac{
        \psi_{b\vec{k}}^{\brac{1}*}\posr\psi_{b\vec{k}}^{\brac{0}}\posr +
        \psi_{b\vec{k}}^{\brac{0}*}\posr\psi_{b\vec{k}}^{\brac{1}}\posr}, \label{eq:den^1_commen}\\
    \tauv^{\brac{1}}\posr & = \frac{1}{2}\Omega^{-1}\sum_{b,\vec{k}}w_{\vec{k}}f_{b\vec{k}}\sqbrac{
        \nabla\psi_{b\vec{k}}^{\brac{1}*}\posr\cdot\nabla\psi_{b\vec{k}}^{\brac{0}}\posr +
        \nabla\psi_{b\vec{k}}^{\brac{0}*}\posr\cdot\nabla\psi_{b\vec{k}}^{\brac{1}}\posr}. \label{eq:KED^1_commen}
\end{align}
The full first-order derivatives of the \emph{total} densities, which are the quantities that enter the first-order potentials, also contain the explicit dependence on $\lambda$,
\begin{equation}
    \frac{\dd\rhot}{\dd\lambda} = \rhov^{\brac{1}} + \frac{\partial\rhot}{\partial\lambda},
    \qquad
    \frac{\dd\taut}{\dd\lambda} = \tauv^{\brac{1}} + \frac{\partial\taut}{\partial\lambda},
    \label{eq:total_density_derivs}
\end{equation}
where $\rhov^{\brac{1}}$ and $\tauv^{\brac{1}}$ of Eqs.~\eqref{eq:den^1_commen} and \eqref{eq:KED^1_commen} are the response through the states only, and the partial derivatives arise from the dependence on the cell volume and of the core densities $\rhoc$ and $\tauc$ on the ionic positions.
The expressions \eqref{eq:den^1_commen} and \eqref{eq:KED^1_commen} do not include changes in the occupancies of states near the Fermi energy, and are therefore valid for systems with a band gap.

\subsubsection{Second derivative of the XC energy}\label{sec:Exc2}
The second order derivative of the XC energy, which enters Eqs.~\eqref{eq:E2_nonvar_mixed} and \eqref{eq:E2_var_general}, is obtained by differentiating the discrete sum of Eq.~\eqref{eq:XC_mgga_energy_sum}, following the approach used for GGAs in Ref.~\cite{DFPT_strain_GGA}.
The first derivative, written in terms of the local potentials of Eqs.~\eqref{eq:mgga_pot_sep_den}--\eqref{eq:mgga_pot_sep_tau}, is
\begin{equation}
    \frac{\partial E^{\mathrm{XC}}}{\partial\lambda} =
    \frac{\Omega}{N_{\mathrm{p}}}\sum_i^{N_{\mathrm{p}}}\bigg[
     V^{\mathrm{XC}}_{\rho}\frac{\partial\rhot}{\partial\lambda} +
     V^{\mathrm{XC}}_{\tau}\frac{\partial\taut}{\partial\lambda}
    \bigg],
    \label{eq:XC_first_deriv}
\end{equation}
where we have used the chain rule on $\mod{\nabla\rhot}$, and the fact that, within the sum over the periodic grid, the term in $\nabla^\nu\brac{\partial\rhot/\partial\lambda}$ can be integrated by parts onto $V^{\mathrm{XC}}_\rho$.
Differentiating again with respect to the second perturbation $\mu$,
\begin{equation}
    \frac{\partial^2 E^{\mathrm{XC}}}{\partial\lambda \partial\mu} =
    \frac{\Omega}{N_{\mathrm{p}}} \sum_i^{N_{\mathrm{p}}} \bigg [
    V^{\mathrm{XC}}_{\rho} \frac{\partial^2 \rhot}{\partial\lambda \partial\mu} +
    V^{\mathrm{XC}}_{\tau} \frac{\partial^2 \taut}{\partial\lambda \partial\mu} +
    \frac{\partial V^{\mathrm{XC}}_{\rho}}{\partial\mu} \frac{\partial \rhot}{\partial\lambda} +
    \frac{\partial V^{\mathrm{XC}}_{\tau}}{\partial\mu} \frac{\partial \taut}{\partial\lambda}
    \bigg ].
    \label{eq:XC_mgga_E2_generic}
\end{equation}
Here $\partial V^{\mathrm{XC}}_\rho/\partial\mu$ and $\partial V^{\mathrm{XC}}_\tau/\partial\mu$ are given by Eqs.~\eqref{eq:mgga_pot_rho_deriv} and \eqref{eq:mgga_pot_tau_deriv} below, with the full derivatives of $\rhot$, $\nabla\rhot$ and $\taut$ replaced by their second order partial derivatives, and it is via those second derivatives of $f^{\mathrm{XC}}$ with respect to $\rho$, $\mod{\nabla\rho}$ and $\tau$ that the change in the XC energy is calculated. 

The external $\tau$ term contributes, from Eq.~\eqref{eq:ext_pot_tau_E0},
\begin{equation}
    \frac{\partial^2 E^{\text{ext}}_{\tau}}{\partial \lambda \partial\mu} =
    \int_{\Omega}\frac{\partial^2 V^{\text{ext}}_{\tau}}{\partial \lambda\partial \mu}\,\tauv\,\dd^3\vec{r},
    \label{eq:ext_pot_tau_E2}
\end{equation}
in which only the potential depends explicitly on $\lambda$ and $\mu$; this is already implicitly included in equations \ref{eq:E2_nonvar_mixed} and \ref{eq:E2_var_general} but is more compactly computed here.

\subsection{Incommensurate perturbations}\label{sec:incommensurate}

\subsubsection{Incommensurate expansions}
So far the perturbation has followed the periodic boundary conditions of the unit cell.
DFPT also allows incommensurate perturbations, provided they can be expressed as a Bloch function with a cell-periodic part and a wave-like part $\mathrm{e}^{\mathrm{i}\vec{q}\cdot\vec{r}}$, where $\vec{q}$ is the wave-vector of the perturbation \cite{DFPT_var}.
A generic quantity $X$ is then expanded as
\begin{equation}
    X\brac{\lambda} = X^{\brac{0}}
                    + \brac{\lambda X^{\brac{1}}_{\vec{q}} + \lambda^* X^{\brac{1}}_{-\vec{q}}}
                    + \brac{\lambda^2 X^{\brac{2}}_{\vec{q},\vec{q}} + 2\lambda\lambda^* X^{\brac{2}}_{\vec{q},-\vec{q}}
                    + \lambda^{*2} X^{\brac{2}}_{-\vec{q},-\vec{q}}} + \cdots.
\end{equation}
The first-order energy vanishes by translational symmetry unless $\vec{q}$ is a reciprocal lattice vector, when the perturbation is commensurate.
For atomic displacements the element $E^{\brac{2}}_{\vec{q},-\vec{q}}$ gives the dynamical matrix at wave-vector $\vec{q}$.
Incommensurate perturbations of this kind do not deform the cell, so no strain-related terms arise.

\subsubsection{Bloch factorisation of densities}
The response of the wavefunction at $\vec{k}$ is a Bloch function with wave-like part $\vec{k}+\vec{q}$,
\begin{equation}
    \psi_{b\vec{k},\vec{q}}^{\brac{1}}\posr = \mathrm{e}^{\mathrm{i}\brac{\vec{k}+\vec{q}}\cdot\vec{r}}u^{\brac{1}}_{b\vec{k},\vec{q}}\posr,
\end{equation}
where $u^{\brac{1}}_{b\vec{k},\vec{q}}$ is cell-periodic.
The first-order density and KED are likewise expressed as a wave-like part and a cell-periodic part,
\begin{equation}
    \rho^{\brac{1}}_{\vec{q}}\posr = \mathrm{e}^{\mathrm{i}\vec{q}\cdot\vec{r}}\bar{\rho}^{\brac{1}}_{\vec{q}}\posr,\qquad
    \tau^{\brac{1}}_{\vec{q}}\posr = \mathrm{e}^{\mathrm{i}\vec{q}\cdot\vec{r}}\bar{\tau}^{\brac{1}}_{\vec{q}}\posr,
\end{equation}
and it is the cell-periodic functions $\bar\rho^{\brac{1}}_{\vec{q}}$ and $\bar\tau^{\brac{1}}_{\vec{q}}$ that are calculated and handled directly.
The same factorisation applies to the local potentials derived from them.
A gradient of such a quantity acts on its cell-periodic part as $\nabla\to\nabla+\mathrm{i}\vec{q}$.

\subsubsection{Incommensurate density expressions}
Substituting the expansion into the expressions for the densities gives terms involving the responses to both $\vec{q}$ and $-\vec{q}$.
Time-reversal symmetry relates the response at $-\vec{k}$ to a perturbation with $-\vec{q}$ to the complex conjugate of that response at $\vec{k}$ to a perturbation with $\vec{q}$ \cite{DFPT_var}, so the two contributions combine and only the response to $\vec{q}$ is needed,
\begin{align}
    \bar{\rho}^{\brac{1}}_{\vec{q}}\posr & = 2\,\Omega^{-1}\sum_{b,\vec{k}}w_{\vec{k}}f_{b\vec{k}}\,
    \brac{u_{b\vec{k}}^{\brac{0}}\posr}^* u_{b\vec{k},\vec{q}}^{\brac{1}}\posr,
    \label{eq:den^1_incommen}\\
    \bar{\tau}^{\brac{1}}_{\vec{q}}\posr & = \Omega^{-1}\sum_{b,\vec{k}}w_{\vec{k}}f_{b\vec{k}}\,
    \brac{\brac{\nabla+\mathrm{i}\vec{k}}u_{b\vec{k}}^{\brac{0}}\posr}^*\cdot\brac{\nabla+\mathrm{i}\brac{\vec{k}+\vec{q}}}u_{b\vec{k},\vec{q}}^{\brac{1}}\posr.
    \label{eq:KED^1_incommen}
\end{align}
The shifts $\vec{k}$ and $\vec{k}+\vec{q}$ in Eq.~\eqref{eq:KED^1_incommen} arise because $\tau$ is built from the gradient of the full Bloch function and not of its cell-periodic part.
For incommensurate perturbations, Eqs.~\eqref{eq:den^1_incommen} and \eqref{eq:KED^1_incommen} must be used instead of Eqs.~\eqref{eq:den^1_commen} and \eqref{eq:KED^1_commen}.
The partial terms $\partial\bar\rhoc/\partial\lambda$ and $\partial\bar\tauc/\partial\lambda$ are added to give the total $\dd\bar\rho_{\text{t},\vec{q}}/\dd\lambda$ and $\dd\bar\tau_{\text{t},\vec{q}}/\dd\lambda$, as in Eq.~\eqref{eq:total_density_derivs}.

\subsubsection{Incommensurate Sternheimer and orthonormality}
The Sternheimer equation now couples states at $\vec{k}$ and $\vec{k}+\vec{q}$,
\begin{equation}
    P_c\brac{\Ham{\brac{0}}{\vec{k}+\vec{q}} - \epsilon_{b\vec{k}}^{\brac{0}}}P_c\ket{u_{b\vec{k},\vec{q}}^{\brac{1}}} = -
    P_c\Ham{\brac{1}}{\vec{k},\vec{q}}\ket{u_{b\vec{k}}^{\brac{0}}},
    \label{eq:Sternheimer_eq_incom}
\end{equation}
where $\Ham{\brac{0}}{\vec{k}+\vec{q}}$ is the cell-periodic Hamiltonian at $\vec{k}+\vec{q}$, in which the substitution $\nabla\to\nabla+\mathrm{i}\brac{\vec{k}+\vec{q}}$ also applies to the $\tau$-dependent terms, and the projection operator is now
\begin{equation}
    P_c = \mathbb{1} - \sum_l^{\text{occ}}\ket{u^{\brac{0}}_{l\vec{k}+\vec{q}}}\bra{u^{\brac{0}}_{l\vec{k}+\vec{q}}}.
\end{equation}
The first-order wavefunctions are constrained to be orthogonal to the zeroth-order wavefunctions at $\vec{k}+\vec{q}$, $\braket{u^{\brac{0}}_{l\vec{k}+\vec{q}}}{u^{\brac{1}}_{b\vec{k},\vec{q}}}=0$.

\subsubsection{Incommensurate second-order energy expressions}
The second derivative $\dd^2E^{\text{el}}/\dd\lambda^*\dd\lambda=2E^{\brac{2}}_{\vec{q},-\vec{q}}$ can be calculated from the variational expression
\begin{align}
    \frac{\dd^2 E^{\text{el}}}{\dd(\lambda_\vec{q})^*\dd\lambda_\vec{q}} = &  \sum_{\vec{k}} w_{\vec{k}}\Bigg[
    2\sum_b f_{b\vec{k}}\angbrac{u_{b\vec{k},\vec{q}}^{\brac{1}}\bigg|\brac{\Ham{\brac{0}}{\vec{k}+\vec{q}} - \epsilon^{\brac{0}}_{b\vec{k}} }\bigg| u_{b\vec{k},\vec{q}}^{\brac{1}} } \nonumber\\& +
    \sum_b f_{b\vec{k}}\Bigg(\angbrac{u_{b\vec{k},\vec{q}}^{\brac{1}}\bigg|\frac{\partial\Ham{}{\vec{k},\vec{q}}}{\partial\lambda_\vec{q}}\bigg| u_{b\vec{k}}^{\brac{0}}} \nonumber\\
    & \qquad + \angbrac{u_{b\vec{k},\vec{q}}^{\brac{1}}\bigg|\frac{\dd\Ham{}{\vec{k},\vec{q}}}{\dd\lambda_\vec{q}}\bigg| u_{b\vec{k}}^{\brac{0}}} + \mathrm{c.c.}\Bigg)\nonumber\\
    & + \sum_b f_{b\vec{k}}\angbrac{u_{b\vec{k}}^{\brac{0}}\bigg|\frac{\partial^{2}}{\partial(\lambda_\vec{q})^*\partial\lambda_\vec{q}}\brac{\KE{}+\PE{ext}}\bigg| u_{b\vec{k}}^{\brac{0}} }
    \Bigg ] \nonumber\\
    & +  \frac{\partial^2E^{\text{H}}}{\partial(\lambda_\vec{q})^*\partial\lambda_\vec{q}}\bigg|_{\rho^{\brac{0}}}
    +  \frac{\partial^2E^{\mathrm{XC}}}{\partial(\lambda_\vec{q})^*\partial\lambda_\vec{q}}\bigg|_{\rho^{\brac{0}},\tau^{\brac{0}}},
    \label{eq:E2_var_general_incommen}
\end{align}
where $\dd\Ham{}{\vec{k},\vec{q}}/\dd\lambda_\vec{q}$ contains the self-consistent response of the Hartree and XC potentials, built from the cell-periodic first-order densities, and $\partial\Ham{}{\vec{k},\vec{q}}/\partial\lambda_\vec{q}$ is the partial derivative at fixed Kohn-Sham states.
A non-variational expression for the mixed derivative with respect to two perturbations with the same wave-vector $\vec{q}$ is
\begin{align}
    \frac{\dd^2 E^{\text{el}}}{\dd(\mu_\vec{q})^*\dd\lambda_\vec{q}} = &  \sum_{\vec{k}}w_{\vec{k}}\Bigg[
    2\sum_b f_{b\vec{k}}\angbrac{u_{b\vec{k},\vec{q}}^{\brac{\mu_{1}}}\bigg|\frac{\partial\Ham{}{\vec{k},\vec{q}}}{\partial\lambda_\vec{q}}\bigg| u_{b\vec{k}}^{\brac{0}}} \nonumber\\
    & \qquad + \sum_b f_{b\vec{k}}\angbrac{u_{b\vec{k}}^{\brac{0}}\bigg|\frac{\partial^{2}}{\partial(\mu_\vec{q})^*\partial\lambda_\vec{q}}\brac{\KE{}+\PE{ext}}\bigg| u_{b\vec{k}}^{\brac{0}} }
    \Bigg ] \nonumber\\
    & +  \frac{\partial^2E^{\text{H}}}{\partial(\mu_\vec{q})^*\partial\lambda_\vec{q}}\bigg|_{\rho^{\brac{0}}}
    +  \frac{\partial^2E^{\mathrm{XC}}}{\partial(\mu_\vec{q})^*\partial\lambda_\vec{q}}\bigg|_{\rho^{\brac{0}},\tau^{\brac{0}}},
    \label{eq:E2_nonvar_general_incommen}
\end{align}
where $u^{\brac{\mu_1}}_{b\vec{k},\vec{q}}$ is the first-order response to $\mu$.
The factor of $2$ arises because differentiating with respect to $\mu^*$ brings in both the response at $\vec{k}+\vec{q}$ to $\mu$ and the response at $\vec{k}-\vec{q}$ to $\mu^*$, which time-reversal symmetry maps onto one another.
Note that in both expressions the partial second derivatives are not incommensurate: the factors $\mathrm{e}^{\pm\mathrm{i}\vec{q}\cdot\vec{r}}$ of the two perturbations cancel.
In particular, $\partial^2E^{\mathrm{XC}}/\partial(\mu_\vec{q})^*\partial\lambda_\vec{q}$ is Eq.~\eqref{eq:XC_mgga_E2_generic}, with the cell-periodic function of the partial derivative of the conjugate perturbation, $\brac{\partial\bar\rho_{\text{t}}/\partial\mu}^*$ and $\brac{\partial\bar\tau_{\text{t}}/\partial\mu}^*$, in place of $\partial\rhot/\partial\mu$ and $\partial\taut/\partial\mu$.

\subsection{First-order meta-GGA potentials}\label{sec:first-order-mgga}
Using the Hamiltonian of Eq.~\eqref{eq:H_KS}, the first-order Hamiltonian is
\begin{equation}
    \Ham{\brac{1}}{} = \hat{T}^{\brac{1}} + V^{\text{H}\brac{1}} + \PE{ext}_{\text{loc}}{}^{\brac{1}} + \PE{ext}_{\text{nl}}{}^{\brac{1}} + \PE{ext}_{\tau}{}^{\brac{1}} + \PE{XC}{}^{\brac{1}}.
\end{equation}
The handling of the Hartree, local and non-local terms is well known \cite{DFPT_var,CASTEP_DFPT}.
We devote our attention to the new terms: the first-order external potential $\PE{ext}_{\tau}{}^{\brac{1}}$ and the first-order XC potential operator $\PE{XC}{}^{\brac{1}}$.
In this section $\dd/\dd\lambda$ denotes the full derivative, so that $\dd\rhot/\dd\lambda$ and $\dd\taut/\dd\lambda$ are given by Eq.~\eqref{eq:total_density_derivs}, with $\dd\brac{\nabla^\nu\rhot}/\dd\lambda=\nabla^\nu\brac{\dd\rhot/\dd\lambda}$; the partial derivative $\partial\Ham{}{}/\partial\lambda$ needed in Sec.~\ref{sec:dfpt} follows by replacing the full derivatives of $\rhot$ and $\taut$ with their partial derivative counterparts.

\subsubsection{Commensurate perturbations}
The first-order operators follow by differentiating the external and XC $\tau$ operators,
\begin{align}
    \frac{\dd \PE{ext}_{\tau}}{\dd\lambda} & = -\half\nabla\cdot\brac{\frac{\partial V^{\text{ext}}_\tau}{\partial\lambda} \nabla},
    \label{eq:mgga_pot_ext_deriv}\\
    \frac{\dd \PE{XC}}{\dd\lambda} & =
    \frac{\dd V^{\mathrm{XC}}_{\rho}}{\dd\lambda} - \half\nabla\cdot\brac{\frac{\dd V^{\mathrm{XC}}_\tau}{\dd\lambda} \nabla}.
    \label{eq:xc_pot_op_deriv_general}
\end{align}
Each of the local potentials has derivatives arising from the changes in the density, the gradient of the density, and the KED.
Differentiating Eq.~\eqref{eq:mgga_pot_sep_den}, applying the chain rule to $\dd\mod{\nabla\rhot}/\dd\lambda=\brac{\nabla^\zeta\rhot/\mod{\nabla\rhot}}\,\dd\brac{\nabla^\zeta\rhot}/\dd\lambda$ (where we treat each component of $\nabla \rho$ as an independent parameter in the manner of White and Bird \cite{White_and_Bird} and $\zeta$ is just the Cartesian index for the gradient operator) and rearranging,
\begin{widetext}
\begin{align}
    \frac{\dd V^{\mathrm{XC}}_{\rho}}{\dd\lambda} = &
    \frac{\partial^2 f^{\mathrm{XC}}}{\partial \rhot^2} \frac{\dd \rhot}{\dd\lambda} +
    \frac{\partial^2 f^{\mathrm{XC}}}{\partial \rhot \partial \mod{\nabla \rhot}}\frac{\nabla_\zeta \rhot}{\mod{\nabla\rhot}} \frac{\dd\brac{\nabla^\zeta\rhot}}{\dd\lambda} +
    \frac{\partial^2 f^{\mathrm{XC}}}{\partial \rhot \partial \taut} \frac{\dd \taut}{\dd\lambda} \nonumber\\
    & -\nabla_\nu \Bigg [
    \brac{
    \frac{\partial^2 f^{\mathrm{XC}}}{\partial \mod{\nabla \rhot}  \partial \rhot } \frac{\dd \rhot}{\dd\lambda} +
    \frac{\partial^2 f^{\mathrm{XC}}}{\partial \mod{\nabla \rhot}  \partial \taut } \frac{\dd \taut}{\dd\lambda}
    } \frac{\nabla^\nu \rhot}{\mod{\nabla \rhot}}  + \frac{\partial f^{\mathrm{XC}}}{\partial \mod{\nabla \rhot}} \frac{1}{\mod{\nabla \rhot}}\frac{\dd \brac{\nabla^\nu \rhot}}{\dd\lambda} \nonumber\\
    & \qquad + \brac{\frac{\partial^2 f^{\mathrm{XC}}}{\partial \mod{\nabla \rhot}^2 } \frac{\nabla_\zeta\rhot \nabla^\nu\rhot}{\mod{\nabla\rhot}^2} - \frac{\partial f^{\mathrm{XC}}}{\partial \mod{\nabla \rhot}}\frac{\nabla_\zeta\rhot \nabla^\nu\rhot}{\mod{\nabla\rhot}^3} }
    \frac{\dd\brac{\nabla^\zeta\rhot}}{\dd\lambda}
    \Bigg ],
    \label{eq:mgga_pot_rho_deriv}
\end{align}
\end{widetext}
where $\nabla^\zeta\rhot\nabla^\nu\rhot$ is an outer product, contracted with $\dd\brac{\nabla^\zeta\rhot}/\dd\lambda$ to give an object with index $\nu$ on which the outer gradient acts, and the simpler
\begin{equation}
    \frac{\dd V^{\mathrm{XC}}_{\tau}}{\dd\lambda} =
    \frac{\partial^2 f^{\mathrm{XC}}}{\partial \taut \partial \rhot} \frac{\dd \rhot}{\dd\lambda} +
    \frac{\partial^2 f^{\mathrm{XC}}}{\partial \taut \partial \mod{\nabla \rhot}} \frac{\nabla_\zeta \rhot}{\mod{\nabla\rhot}} \frac{\dd\brac{\nabla^\zeta\rhot}}{\dd\lambda} +
    \frac{\partial^2 f^{\mathrm{XC}}}{\partial \taut^2} \frac{\dd \taut}{\dd\lambda}.
    \label{eq:mgga_pot_tau_deriv}
\end{equation}
Equations~\eqref{eq:xc_pot_op_deriv_general}--\eqref{eq:mgga_pot_tau_deriv}, together with Eq.~\eqref{eq:mgga_pot_ext_deriv}, define the first-order meta-GGA potentials under a perturbation $\lambda$.
They differ from the GGA case in that $\dd V^{\mathrm{XC}}_\tau/\dd\lambda$ is non-zero and couples to all three of $\rhot$, $\nabla\rhot$ and $\taut$, and in that $\dd V^{\mathrm{XC}}_\rho/\dd\lambda$ acquires terms from the first-order $\taut$.
The second partial derivatives of $f^{\mathrm{XC}}$ appearing in Eqs.~\eqref{eq:mgga_pot_rho_deriv} and \eqref{eq:mgga_pot_tau_deriv} are not derived by hand for each functional, and there are two routes to them.
They can be computed as finite differences of the first derivatives, which are needed for the ground state in any case, or they can be obtained directly from Libxc \cite{LibXC}, which provides second derivatives for many functionals.
Libxc expresses the functional in terms of $\sigma=\mod{\nabla\rhot}^2$, so its derivatives are converted with the chain rule, for instance $\partial f^{\mathrm{XC}}/\partial\mod{\nabla\rhot}=2\mod{\nabla\rhot}\,\partial f^{\mathrm{XC}}/\partial\sigma$ and $\partial^2 f^{\mathrm{XC}}/\partial\mod{\nabla\rhot}^2=2\,\partial f^{\mathrm{XC}}/\partial\sigma+4\sigma\,\partial^2 f^{\mathrm{XC}}/\partial\sigma^2$.
Where $\mod{\nabla\rhot}\to0$, the terms in $1/\mod{\nabla\rhot}$ and $1/\mod{\nabla\rhot}^3$ in Eq.~\eqref{eq:mgga_pot_rho_deriv} are individually ill-conditioned, although their combination is regular; in the implementation they are regularised by a smooth switching function, given in the Supplemental Material.
In the first-order Hamiltonian, the terms $V^{\text{H}\brac{1}}$, $\dd V^{\mathrm{XC}}_\rho/\dd\lambda$ and $\dd V^{\mathrm{XC}}_\tau/\dd\lambda$ depend on the first-order densities, and are therefore updated at each iteration of the self-consistent solution of Eq.~\eqref{eq:Sternheimer_proj}.

\subsubsection{Incommensurate perturbations}
For an incommensurate perturbation of wave-vector $\vec{q}$ we calculate the cell-periodic functions of the first-order potentials, using the cell-periodic first-order densities of Eqs.~\eqref{eq:den^1_incommen}--\eqref{eq:KED^1_incommen} \cite{CASTEP_DFPT}.
Equations~\eqref{eq:mgga_pot_rho_deriv} and \eqref{eq:mgga_pot_tau_deriv} apply; the zeroth-order quantities, the derivatives of $f^{\mathrm{XC}}$ and $\nabla\rhot$, are periodic, while each gradient of a first-order quantity becomes $\nabla\to\nabla+\mathrm{i}\vec{q}$ when acting on its cell-periodic part.
In particular $\dd\brac{\nabla^\zeta\rhot}/\dd\lambda\to\brac{\nabla^\zeta+\mathrm{i}q^\zeta}\,\dd\bar\rho_{\text{t},\vec{q}}/\dd\lambda$ and the outer gradient in Eq.~\eqref{eq:mgga_pot_rho_deriv} becomes $\nabla^\nu+\mathrm{i}q^\nu$.
The first-order differential operator, Eq.~\eqref{eq:xc_pot_op_deriv_general} acts on a state at $\vec{k}$ to give a state at $\vec{k}+\vec{q}$,
\begin{equation}
    \sqbrac{\PE{XC}{}^{\brac{1}}_{\vec{q}}\posr}u_{b\vec{k}}\posr = \bar{V}^{\mathrm{XC}\brac{1}}_{\rho,\vec{q}}\posr\,u_{b\vec{k}}\posr
    - \half\brac{\nabla+\mathrm{i}\brac{\vec{k}+\vec{q}}}\cdot\brac{\bar{V}^{\mathrm{XC}\brac{1}}_{\tau,\vec{q}}\posr\brac{\nabla+\mathrm{i}\vec{k}}u_{b\vec{k}}\posr},
    \label{eq:Hxc1_q}
\end{equation}
where $\bar{V}^{\mathrm{XC}\brac{1}}_{\rho,\vec{q}}$ and $\bar{V}^{\mathrm{XC}\brac{1}}_{\tau,\vec{q}}$ are the cell-periodic parts of Eqs.~\eqref{eq:mgga_pot_rho_deriv} and \eqref{eq:mgga_pot_tau_deriv}, and similarly for $\PE{ext}_\tau{}^{\brac{1}}$ with $\bar V^{\mathrm{XC}\brac{1}}_{\tau,\vec{q}}\to\partial\bar V^{\text{ext}}_{\tau,\vec{q}}/\partial\lambda$.
The outer gradient carries $\vec{k}+\vec{q}$ and the inner gradient $\vec{k}$ because the operator maps a state at $\vec{k}$ to one at $\vec{k}+\vec{q}$.

\subsubsection{Relation to electron-phonon coupling}
Although not demonstrated in this paper, the first-order Hamiltonian for an incommensurate atomic displacement is the quantity required for the electron-phonon coupling matrix elements,
\begin{equation}
    g_{mn}\brac{\vec{k},\vec{q}}\;\propto\;\angbrac{u^{\brac{0}}_{m\vec{k}+\vec{q}}\Big|\Ham{\brac{1}}{\vec{k},\vec{q}}\Big|u^{\brac{0}}_{n\vec{k}}},
\end{equation}
which are then contracted with the phonon eigenvectors and normalised by the phonon frequency and ionic masses.
With a meta-GGA this screened first-order Hamiltonian contains the $\tau$-dependent operator of Eq.~\eqref{eq:Hxc1_q}, whose matrix elements involve the gradients of both states, so omitting it would miss its contribution to the coupling; since it follows directly from the expressions above, no finite-displacement supercell is needed.

\section{Results}\label{sec:results}
We assess the implementation in three steps.
First, we verify it against finite differences (FD) computed with the same code and settings (Sec.~\ref{sec:verif}), which isolates errors in the derivation and the implementation.
In silicon we test the elastic constants, the internal-strain tensor and phonons at wave-vectors incommensurate with the primitive cell, and in wurtzite AlN, a polar crystal of lower symmetry, we test the zone-centre phonons, the Born effective charges, and the elastic and piezoelectric constants.
The tests verify the r2SCAN implementation; each is repeated with PBE, for which there are no meta-GGA terms and the DFPT implementation is already established \cite{CASTEP_DFPT}, as a benchmark of the agreement to be expected between DFPT and finite differences with these settings.
Second, we compare the responses of silicon and AlN with experiment and with other methods (Sec.~\ref{sec:compare}), to establish what r2SCAN gains over PBE.
Finally, we apply the method to rhombohedral BaTiO$_3$ (Sec.~\ref{sec:bto}), comparing the structure with experiment and the responses with an independent r2SCAN DFPT implementation and with the hybrid functional PBE0 \cite{PBE0_ref}.

\subsection{Computational details}\label{sec:comp-details}
All calculations used the development version of \textsc{castep-v27} \cite{CASTEP,CASTEP_DFPT} containing the meta-GGA DFPT derivatives described above, with the PBE \cite{PBE} and r2SCAN \cite{R2SCAN} functionals evaluated through Libxc \cite{LibXC}, which also supplies the second derivatives of $f^{\mathrm{XC}}$.
On-the-fly norm-conserving pseudopotentials were generated by \textsc{castep}, with the same settings for both functionals.
For PBE calculations, we use pseudopotentials generated from a PBE reference calculation. We find that although r2SCAN greatly reduces the numerical instability compared to SCAN, for heavier elements, it still struggles to produce well conditioned r2SCAN pseudopotentials. We therefore use the slightly less accurate, but more numerically stable rSCAN \cite{RSCAN} functional for generating our atomic reference for the pseudopotentials and use these for the r2SCAN functionals.
All pseudopotentials include non-linear core corrections, with a core kinetic energy density, and a non-zero $V_\tau^{\mathrm{ext}}$, so every test exercises these terms.
All materials are non-metallic and the calculations are spin-degenerate.
Brillouin-zone integrals used Monkhorst-Pack grids \cite{MPgrid} that include $\Gamma$.

For silicon the plane-wave cut-off was $350$~eV, set by the \texttt{extreme} basis precision, the $\vec{k}$-point grid was $12\times12\times12$ and the fine grid scale was $3$, chosen so that the total energy is converged below $0.1$~meV/atom.
For AlN the cut-off was $1350$~eV, again from the \texttt{extreme} basis precision, and the $\vec{k}$-point grid $13\times13\times7$.
For BaTiO$_3$ we use the rhombohedral $R3m$ phase, which has five atoms in the primitive cell and is the stable ground state, so all responses are finite.
The cut-off was $1350$~eV and the $\vec{k}$-point grid $11\times11\times11$, chosen from the convergence of the total energy, forces and stress with grid density.
For both AlN and BaTiO$_3$ a fine grid scale of 2 was sufficient for the energy to be converged below $0.1$~meV/atom.
Phonons were computed on a $4\times4\times4$ $\Gamma$-centred $\vec{q}$-grid and Fourier interpolated for the dispersion, with the acoustic sum rule applied.
Tetragonal BaTiO$_3$ was also calculated, with the $\vec{k}$-point grid chosen in the same way, and is reported in the Supplemental Material.

The XC energy and potential are integrated on a denser real-space grid than the other terms in the calculation; this suppresses the violation of translational invariance arising from finite sampling \cite{Durham_2025}.
The XC grid scale, which multiplies the fine grid scale, was $2$ for PBE and $3$ for r2SCAN.
These were chosen to suppress the violation of translation invariance below $10^{-4}$~eV for the whole cell.
The same XC grid scales were used for all systems.

The total energy was converged to at least $10^{-10}$~eV/atom, in all systems.
Geometries were relaxed with a force tolerance of $5\times10^{-4}$~eV$/\Ang$ and a stress tolerance of $5\times10^{-4}$~GPa, and every response calculation was performed at the relaxed geometry of the functional used.
First-order wavefunctions were found with the variational solver \cite{CASTEP_DFPT}, with the response tolerances set to $5\times10^{-6}$ (in eV$/\Ang^{2}$ for phonons and in eV for strain).

Finite-difference references used the same settings and the same relaxed geometries, with ionic displacements of $0.01$~bohr and fractional strains of $10^{-3}$ (the \textsc{castep} defaults), and are possible for all of the derived properties except the dielectric tensor, which would require a finite-field implementation which is currently not available in \textsc{castep}.
The response to the finite displacement of the ions gives the dynamical matrices and Born effective charges, and the response to the finite strain of the cell gives the elastic and piezoelectric constants and the force-response internal-strain tensor.
These were combined to compute the relaxed-ion corrections to the piezoelectric and elastic tensors.
Only the non-diagonal supercells\cite{NONDIAGONAL_PHONON}, used for the finite-displacement phonons at $\vec{q}\neq0$, had a slightly different $\vec{k}$-point sampling density from the DFPT calculations.

\subsection{Verification against finite differences}\label{sec:verif}

\subsubsection{Commensurate perturbations}\label{sec:verif-comm}

\paragraph{Silicon.}
Table~\ref{tab:Si_Cij_dfpt_vs_fd} compares the elastic constants and the internal-strain tensor of silicon from DFPT with finite strain, at the relaxed lattice parameter of each functional ($5.4669$~\AA\ for PBE and $5.4348$~\AA\ for r2SCAN).
All elastic constants agree to within $0.03$~GPa and the internal-strain tensor to within $0.007$~eV$/\Ang$.
By symmetry $C^{11}$ and $C^{12}$ have no ionic relaxation, so the relaxed-ion $C^{44}$, which differs from the frozen-ion value by $-24.7$~GPa (PBE) and $-26.0$~GPa (r2SCAN), is the test of the mixed strain--displacement derivatives given in the Supplemental Material.

\begin{table}
\centering
\begin{tabular}{@{}llrrrrr@{}}
\toprule
Silicon & & $C^{11}$ & $C^{12}$ & $C^{44}$ (relaxed-ion) & $C^{44}$ (frozen-ion) & $\Lambda$ \\ \midrule
PBE    & DFPT  & 153.614 & 55.904 & 75.364 & 100.073 & 9.0913 \\
       & FD    & 153.624 & 55.909 & 75.365 & 100.096 & 9.0978 \\
       & Diff. & $-0.010$ & $-0.006$ & $-0.001$ & $-0.023$ & $-0.0065$ \\ \midrule
r2SCAN & DFPT  & 169.509 & 61.008 & 83.174 & 109.156 & 9.5318 \\
       & FD    & 169.536 & 61.030 & 83.174 & 109.149 & 9.5323 \\
       & Diff. & $-0.027$ & $-0.022$ & $\phantom{-}0.000$ & $\phantom{-}0.007$ & $-0.0005$ \\ \bottomrule
\end{tabular}
\caption{Elastic constants $C^{ij}$ (GPa) and the force-response internal-strain tensor $\Lambda$ (eV$/\Ang$, the $\Lambda^{xzy}$-type component of Si1) of silicon from DFPT and finite strain (FD) with PBE and r2SCAN, each at its own relaxed lattice parameter; Diff.\ is DFPT $-$ FD.}
\label{tab:Si_Cij_dfpt_vs_fd}
\end{table}

\paragraph{Aluminium nitride.}
Wurtzite AlN is a wide band-gap semiconductor with a strong piezoelectric response, used to make ultraviolet LEDs \cite{AlN_UV_LED}.
As a polar crystal of lower symmetry than silicon, it tests atomic displacement at $\Gamma$, the electric-field response, strain, and the mixed strain--displacement and strain--field derivatives together.
The $\Gamma$-point phonon frequencies from DFPT agree with those from finite displacement to within $0.12$~cm$^{-1}$ for every mode, with both functionals; the individual frequencies are given in the Supplemental Material.
The frequencies are compared without the non-analytic (LO--TO) term, so this comparison does not involve the electric-field response, which we verify separately below.

Table~\ref{tab:AlN_cij_dfpt_vs_fd} compares the relaxed-ion elastic and piezoelectric tensors from DFPT with those from finite strain.
For r2SCAN every relaxed-ion elastic constant agrees to within $0.09$~GPa and every piezoelectric constant to within $0.0031$~C$/\text{m}^{2}$.
In the PBE benchmark the relaxed-ion $C^{11}$, $C^{12}$ and $C^{66}$ differ by $0.7$~GPa ($0.2\%$ of $C^{11}$), and the remaining relaxed-ion constants agree to within $0.2$~GPa; the piezoelectric constants agree to within $0.0051$~C$/\text{m}^{2}$.
This difference is noise in the finite-strain forces: converging the forces in the strained cells to $10^{-6}$~eV$/\Ang$ reduces it to below $0.03$~GPa for PBE (bracketed values in Table~\ref{tab:AlN_cij_dfpt_vs_fd}; see the Supplemental Material).
The frozen-ion constants, which agree to within $0.09$~GPa for the elastic and $0.004$~C$/\text{m}^{2}$ for the piezoelectric constants with both functionals, are given in the Supplemental Material.

\begin{table*}
\centering
\setlength{\tabcolsep}{3pt}
\resizebox{\textwidth}{!}{%
\begin{tabular}{@{}llrrrrrrrrr@{}}
\toprule
AlN & & $C^{11}$ & $C^{12}$ & $C^{31}$ & $C^{33}$ & $C^{44}$ & $C^{66}$ & $e^{15}$ & $e^{31}$ & $e^{33}$ \\ \midrule
PBE    & DFPT  & 371.26 & 125.98 & 95.70 & 355.23 & 110.57 & 122.64 & $-0.3196$ & $-0.5869$ & $\phantom{-}1.4424$ \\
       & FD    & 370.58 (371.29) & 126.69 (125.96) & 95.77 (95.69) & 355.43 (355.23) & 110.51 (110.55) & 121.95 (122.66) & $-0.3214$ ($-0.3205$) & $-0.5876$ ($-0.5870$) & $\phantom{-}1.4373$ ($1.4383$) \\
       & Diff. & $\phantom{-}0.68$ ($-0.03$) & $-0.71$ ($\phantom{-}0.01$) & $-0.07$ ($\phantom{-}0.01$) & $-0.20$ ($\phantom{-}0.00$) & $\phantom{-}0.06$ ($\phantom{-}0.01$) & $\phantom{-}0.69$ ($-0.02$) & $\phantom{-}0.0018$ ($0.0009$) & $\phantom{-}0.0007$ ($0.0002$) & $\phantom{-}0.0051$ ($0.0041$) \\ \midrule
r2SCAN & DFPT  & 407.72 & 136.96 & 103.05 & 388.82 & 122.59 & 135.38 & $-0.3255$ & $-0.6017$ & $\phantom{-}1.4875$ \\
       & FD    & 407.81 (407.76) & 137.01 (136.99) & 102.97 (103.03) & 388.79 (388.76) & 122.56 (122.61) & 135.40 (135.38) & $-0.3271$ ($-0.3257$) & $-0.5993$ ($-0.6009$) & $\phantom{-}1.4844$ ($1.4844$) \\
       & Diff. & $-0.09$ ($-0.04$) & $-0.05$ ($-0.03$) & $\phantom{-}0.08$ ($\phantom{-}0.02$) & $\phantom{-}0.03$ ($\phantom{-}0.07$) & $\phantom{-}0.03$ ($-0.02$) & $-0.02$ ($\phantom{-}0.00$) & $\phantom{-}0.0015$ ($\phantom{-}0.0002$) & $-0.0023$ ($-0.0008$) & $\phantom{-}0.0031$ ($0.0031$) \\ \bottomrule
\end{tabular}%
}
\caption{Relaxed-ion elastic constants $C^{ij}$ (GPa) and piezoelectric constants $e^{ij}$ (C$/\text{m}^{2}$) of wurtzite AlN from DFPT and finite strain (FD) with PBE and r2SCAN; Diff.\ is DFPT $-$ FD. Values in brackets are from finite strain with the forces in the strained cells converged to $10^{-6}$~eV$/\Ang$ (see the Supplemental Material).}
\label{tab:AlN_cij_dfpt_vs_fd}
\end{table*}

To verify the electric-field response, and in particular the mixed displacement--electric-field derivative, we obtain the Born effective charges independently from finite differences of the Berry-phase polarisation of the displaced cells \cite{KingSmith_Vanderbilt_1993}, with no electric-field response calculation.
Table~\ref{tab:AlN_efield} shows that the two routes agree to within $0.0014\,e$ ($0.06\%$) for both functionals.
Together with the piezoelectric constants above, obtained from the change in polarisation under finite strain, this verifies the electric-field response.
The electronic dielectric constants have no finite-difference counterpart here; the static constants combine them with the Born effective charges and zone-centre phonons verified above.

\begin{table}
\centering
\begin{tabular}{@{}llrrrrr@{}}
\toprule
 & & $Z^{*}_{\text{Al}}$ DFPT & $Z^{*}_{\text{Al}}$ FD & Diff. & $\varepsilon_\infty$ & $\varepsilon_0$ \\ \midrule
PBE    & $xx$ & 2.5098 & 2.5112 & $-0.0014$ & 4.47 & 8.12 \\
       & $zz$ & 2.6687 & 2.6690 & $-0.0002$ & 4.69 & 9.57 \\ \midrule
r2SCAN & $xx$ & 2.5086 & 2.5100 & $-0.0014$ & 4.12 & 7.56 \\
       & $zz$ & 2.6613 & 2.6617 & $-0.0004$ & 4.31 & 8.88 \\ \bottomrule
\end{tabular}
\caption{Born effective charge of aluminium, $Z^{*}_{\text{N}}=-Z^{*}_{\text{Al}}$, of wurtzite AlN from DFPT and from finite differences of the Berry-phase polarisation (FD; default step $0.01$~bohr), with PBE and r2SCAN; Diff.\ is DFPT $-$ FD. The electronic and static dielectric constants from DFPT are also given.}
\label{tab:AlN_efield}
\end{table}

Across these commensurate tests the differences with r2SCAN are of the same size as those of the PBE benchmark.
The meta-GGA terms therefore introduce no differences beyond those expected from the comparison with finite differences.

\subsubsection{Incommensurate perturbations}\label{sec:verif-incomm}
We verify the incommensurate formalism by computing phonons at non-zero wave-vector in silicon with DFPT and with finite displacement in non-diagonal supercells \cite{Phonon_direct_method}.
The wave-vectors are those of a $4\times4\times4$ $\Gamma$-centred $\vec{q}$-grid, and the $\vec{k}$-point grids are multiples of this grid so that $\vec{k}+\vec{q}$ lies on the $\vec{k}$-point grid of the DFPT calculation.
The acoustic sum rule and the LO-TO splitting are switched off, so that the comparison is of the raw dynamical matrices.
At $\Gamma$, where finite displacement uses the primitive cell, the optical mode agrees to within $0.12$~cm$^{-1}$; the acoustic modes are omitted, since without the acoustic sum rule they are non-zero only through the breaking of translational symmetry ($2.2$~cm$^{-1}$ for PBE and $5.1$~cm$^{-1}$ for r2SCAN in DFPT).
At the $42$ non-zero-$\vec{q}$ frequencies of the $4\times4\times4$ grid the root-mean-square difference is $0.27$~cm$^{-1}$ for r2SCAN, against $0.36$~cm$^{-1}$ for the PBE benchmark, and the largest is $0.80$ and $0.93$~cm$^{-1}$ respectively, against frequencies up to $\sim 500$~cm$^{-1}$; the frequencies at $\Gamma$, X and L are given in the Supplemental Material.
The differences do not change with the finite-displacement step ($0.0005$--$0.002$~\AA), so they are not due to truncation error in the finite differences.
The finite-displacement supercells take their $\vec{k}$-point spacing from the self-consistent grid, so their sampling has a comparable density ($0.8$ to $1.3$ times that of the DFPT grid).
However, they use unshifted Monkhorst-Pack grids, so the set of $\vec{k}$-points differs from that of the DFPT calculation, and we attribute the remaining differences to this.

\subsection{Comparison with experiment and other methods}\label{sec:compare}

\paragraph{Silicon.}
Having established that the implementation reproduces finite differences, we now ask what r2SCAN gains over PBE.
Experimental elastic constants are measured at finite temperature and the calculations exclude zero-point motion, so we compare at the level of a few GPa.
Table~\ref{tab:Si_Cij_theory_vs_expt} places the relaxed-ion values of silicon alongside experiment, the hybrid functional HSE and the many-body random phase approximation (RPA) of Ref.~\cite{expt_theor_comp_Cij_si_C}, and an independent r2SCAN calculation \cite{Haxhijaj2026}.
At this level r2SCAN removes most of the PBE underestimate: PBE is up to $12.2$~GPa below experiment (in $C^{11}$), whereas r2SCAN is within $3.9$~GPa for all three constants, comparable to HSE (within $4.1$~GPa); the RPA is closer in $C^{11}$ and $C^{12}$ but $10.1$~GPa above experiment in $C^{44}$. This is consistent with Ref.~\cite{Haxhijaj2026}.
Our r2SCAN values also agree with the independent projector-augmented-wave calculation of Ref.~\cite{Haxhijaj2026} to within $1.2$~GPa, a check against a different code and pseudopotential method.

\begin{table*}
\centering
\begin{tabular}{@{}ccccccccc@{}}
\toprule
 &
  \begin{tabular}[c]{@{}c@{}}PBE\\ (this work)\end{tabular} &
  \begin{tabular}[c]{@{}c@{}}r2SCAN\\ (this work)\end{tabular} &
  \begin{tabular}[c]{@{}c@{}}HSE\\ \cite{expt_theor_comp_Cij_si_C}\end{tabular} &
  \begin{tabular}[c]{@{}c@{}}RPA\\ \cite{expt_theor_comp_Cij_si_C}\end{tabular} &
  \begin{tabular}[c]{@{}c@{}}r2SCAN\\ \cite{Haxhijaj2026}\end{tabular} &
  \begin{tabular}[c]{@{}c@{}}Expt\\ \cite{Hall_silicon_Cij}\end{tabular} &
  \begin{tabular}[c]{@{}c@{}}Expt\\ \cite{Perrin_silicon_Cij}\end{tabular} &
  \begin{tabular}[c]{@{}c@{}}Expt\\ \cite{McSkimin_silicon_Cij}\end{tabular} \\ \midrule
$C^{11}$ & 153.61 & 169.51 & 169.7 & 166.08 & 170 & 165.64 & 165.77 & 165.7 \\
$C^{12}$ & 55.90  & 61.01  & 63.01 & 65.82  & 62  & 63.94  & 63.92  & 63.9  \\
$C^{44}$ & 75.36  & 83.17  & 82    & 89.58  & 82  & 79.51  & 79.62  & 79.5  \\ \bottomrule
\end{tabular}
\caption{Elastic constants of silicon (GPa). The PBE and r2SCAN values labelled ``this work'' are the relaxed-ion DFPT values of Table~\ref{tab:Si_Cij_dfpt_vs_fd}, each at its own relaxed lattice parameter. The HSE and RPA values are those of Ref.~\cite{expt_theor_comp_Cij_si_C}. The r2SCAN values of Ref.~\cite{Haxhijaj2026}, from a projector-augmented-wave calculation, are the calculated values at their equilibrium lattice constant, without correction for zero-point motion, and are compared here with uncorrected experimental values.}
\label{tab:Si_Cij_theory_vs_expt}
\end{table*}

\begin{figure}
\centering
\includegraphics[width=\columnwidth]{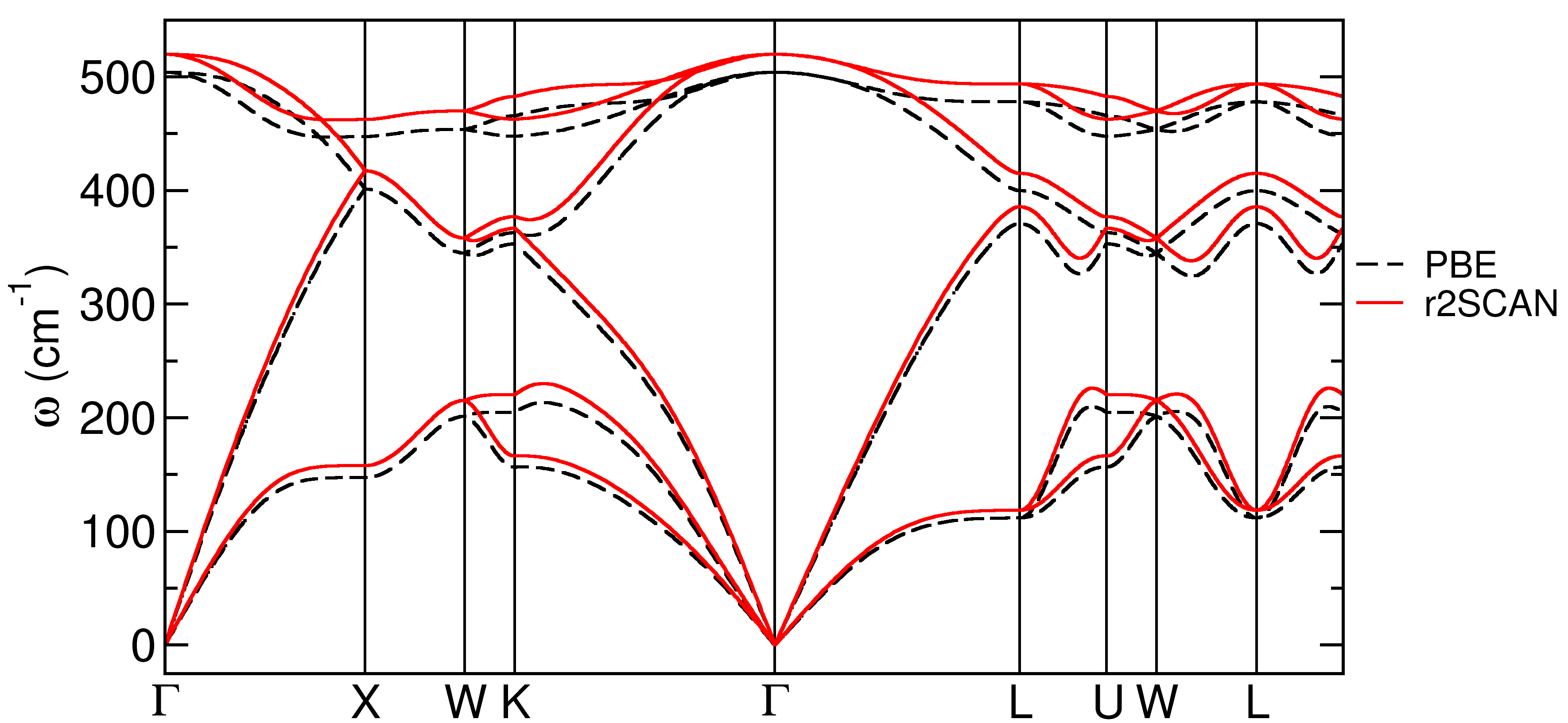}
\caption{Phonon dispersion of silicon from DFPT with PBE (black dashed) and r2SCAN (red), each at its own relaxed lattice parameter, interpolated from the $4\times4\times4$ $\Gamma$-centred $\vec{q}$-grid with the acoustic sum rule applied for the plot only. The abscissa is in fractional reciprocal-lattice units, so the two functionals share one axis.}
\label{fig:Si_disp}
\end{figure}

Because the incommensurate response is computed in the primitive cell, the full meta-GGA phonon dispersion follows directly from the $4\times4\times4$ $\vec{q}$-grid, with no supercells (Fig.~\ref{fig:Si_disp}).
All frequencies are real, and r2SCAN stiffens the phonons along the whole path, by about $15$~cm$^{-1}$ for the optical branches and by less for the acoustic ones, consistent with its smaller lattice parameter.

\paragraph{Aluminium nitride.}
As for silicon, r2SCAN brings the elastic constants of AlN close to experiment, whereas the piezoelectric constants are almost insensitive to the functional.
Table~\ref{tab:AlN_theory_vs_expt} compares the relaxed-ion elastic and piezoelectric constants with measurements on single crystals and with an HSE calculation.
The experimental values scatter by more than their stated uncertainties \cite{Urban_AlScN_2021}, so the comparison is made with two independent sets: Brillouin scattering \cite{McNeil_AlN_expt}, which has no piezoelectric values, and bulk acoustic wave measurements \cite{Sotnikov_AlN_expt}.
With r2SCAN every elastic constant is within $5.2$~GPa of the bulk-acoustic-wave values and, except for $C^{12}$, within $4.4$~GPa of the Brillouin-scattering values ($C^{12}$ is $12$~GPa below them), whereas PBE is $31$ and $32$~GPa below the bulk-acoustic-wave values in $C^{11}$ and $C^{33}$.
The HSE values of Ref.~\cite{AlN_HSE} are within $5.3$~GPa of the r2SCAN values, except for $C^{31}$ ($7$~GPa higher) and $C^{33}$ ($8$~GPa lower).
With both functionals the relaxed-ion $e^{15}$ and $e^{31}$ lie within the experimental uncertainties, and $e^{33}$ is $1.44$ (PBE) and $1.49$ (r2SCAN) against $1.34\pm0.10$~C$/\text{m}^{2}$; the two functionals differ by at most $0.05$~C$/\text{m}^{2}$.

\begin{table*}
\centering
\resizebox{\textwidth}{!}{%
\begin{tabular}{@{}lrrrrrrrrr@{}}
\toprule
 & $C^{11}$ & $C^{12}$ & $C^{31}$ & $C^{33}$ & $C^{44}$ & $C^{66}$ & $e^{15}$ & $e^{31}$ & $e^{33}$ \\ \midrule
PBE (this work)    & 371.26 & 125.98 & 95.70 & 355.23 & 110.57 & 122.64 & $-0.320$ & $-0.587$ & $\phantom{-}1.442$ \\
r2SCAN (this work) & 407.72 & 136.96 & 103.05 & 388.82 & 122.59 & 135.38 & $-0.326$ & $-0.602$ & $\phantom{-}1.488$ \\
HSE \cite{AlN_HSE} & 413.0 & 142.1 & 110.2 & 380.8 & 123.5 & 135.45 & -- & -- & -- \\
Expt.\ \cite{McNeil_AlN_expt} & $411\pm10$ & $149\pm10$ & $99\pm4$ & $389\pm10$ & $125\pm5$ & $131\pm10$ & -- & -- & -- \\
Expt.\ \cite{Sotnikov_AlN_expt} & $402.5\pm0.5$ & $135.6\pm0.5$ & $101\pm2$ & $387.6\pm1$ & $122.9\pm0.5$ & $133.5$ & $-0.32\pm0.05$ & $-0.60\pm0.20$ & $\phantom{-}1.34\pm0.10$ \\ \bottomrule
\end{tabular}%
}
\caption{Relaxed-ion elastic constants (GPa) and piezoelectric constants (C$/\text{m}^{2}$) of wurtzite AlN from DFPT, an HSE calculation, and experiments on single crystals. The $C^{66}$ of Ref.~\cite{Sotnikov_AlN_expt} is calculated from $(C^{11}-C^{12})/2$.}
\label{tab:AlN_theory_vs_expt}
\end{table*}

As a check of our setup, our PBE values agree with the plane-wave PBE calculation of Ref.~\cite{Urban_AlScN_2021}: the elastic constants to within $6.3$~GPa (in $C^{31}$) and the piezoelectric constants to within $0.04$~C$/\text{m}^{2}$ (their values are $e^{33}=1.48$, $e^{31}=-0.58$ and $e^{15}=-0.32$~C$/\text{m}^{2}$).

\subsection{Application: rhombohedral BaTiO$_3$}\label{sec:bto}
BaTiO$_3$ is a prototypical ferroelectric perovskite, and its large dielectric and piezoelectric response has made it one of the most widely studied lead-free piezoelectrics \cite{Acosta_BaTiO3_review}.
To show the method in production use, we apply it to the ground state of BaTiO$_3$ at low temperature, which is rhombohedral (space group $R3m$, 5 atoms in the primitive cell) \cite{Kwei_BaTiO3}.
Of the polar phases of BaTiO$_3$ this is the one that is dynamically stable, so every response is finite and the lattice dynamics at arbitrary $\vec{q}$ is physical.
The tetragonal phase, which is more commonly found at room temperature but is dynamically unstable, is treated in the Supplemental Material, where the relaxed-ion components that couple to the unstable mode are not defined.
The calculation settings are given in Sec.~\ref{sec:comp-details}.

Table~\ref{tab:BTO_struct} compares the relaxed structures with experiment.
r2SCAN reduces the error in the lattice parameter from $1.5\%$ to $0.5\%$ and in the volume from $4.6\%$ to $1.6\%$; the rhombohedral angle is within $0.13^{\circ}$ of experiment for both.
The $R3m$ phase lies $11.6$ (PBE) and $8.9$ (r2SCAN) meV per formula unit below the tetragonal $P4mm$ phase, the correct ordering at low temperature.

\begin{table}
\centering
\begin{tabular}{@{}lrrr@{}}
\toprule
 & $a$ (\AA) & $\alpha$ ($^{\circ}$) & Volume (\AA$^{3}$) \\ \midrule
PBE & 4.0641 & 89.709 & 67.12 \\
r2SCAN & 4.0254 & 89.800 & 65.23 \\
Expt.\ (15~K) \cite{Kwei_BaTiO3} & 4.004 & 89.84 & 64.19 \\ \bottomrule
\end{tabular}
\caption{Primitive-cell lattice parameter, rhombohedral angle and volume of $R3m$ BaTiO$_3$. The experimental volume is calculated from the experimental $a$ and $\alpha$.}
\label{tab:BTO_struct}
\end{table}

\begin{figure}
\centering
\includegraphics[width=\columnwidth]{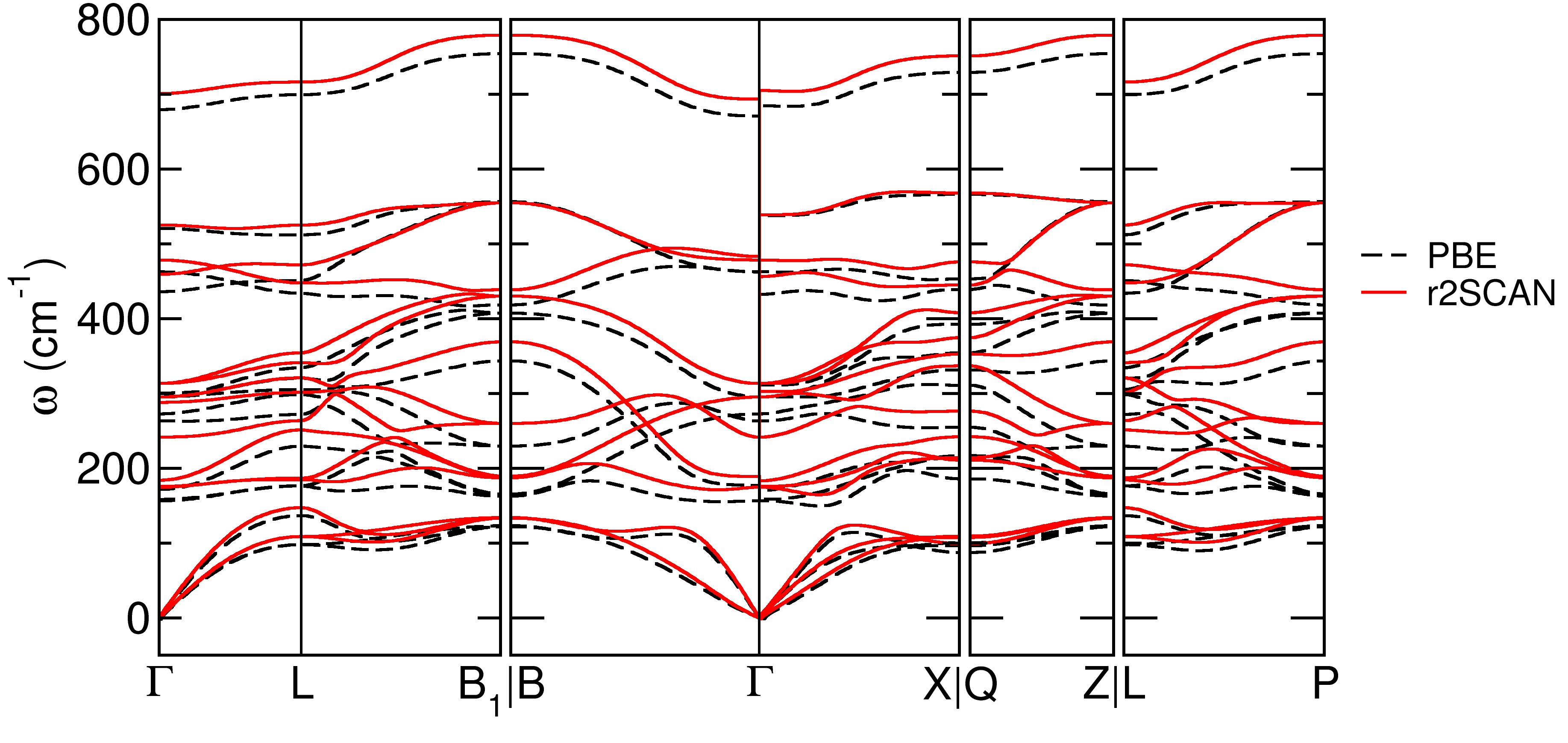}
\caption{Phonon dispersion of $R3m$ BaTiO$_3$ with PBE (black dashed) and r2SCAN (red), each at its own relaxed structure, interpolated from DFPT on a $4\times4\times4$ $\Gamma$-centred $\vec{q}$-grid with the acoustic sum rule applied. The dispersion is plotted along the high-symmetry path of the rhombohedral Brillouin zone, with the abscissa in fractional reciprocal-lattice units so that the two functionals share one axis.}
\label{fig:BTO_disp}
\end{figure}

The phonon dispersion (Fig.~\ref{fig:BTO_disp}) requires the incommensurate formalism, and is the part of this application that is, to our knowledge, not yet available with the algorithmic-differentiation approach of Ref.~\cite{Ploumhans2026}.
Both functionals give real frequencies throughout the zone, confirming that the relaxed $R3m$ structures are dynamically stable, apart from small negative values ($-2.6$ and $-1.2$~cm$^{-1}$) in the acoustic branch within $0.01$ of $\Gamma$, which are at the level of the sum-rule and interpolation error.
The softest mode away from $\Gamma$ is at $(\tfrac14,0,\tfrac14)$, at $58.4$~cm$^{-1}$ (PBE) and $69.2$~cm$^{-1}$ (r2SCAN), and the lowest zone-centre optical mode is at $156.3$ and $174.6$~cm$^{-1}$.
r2SCAN stiffens the optical branches throughout, with the top of the spectrum at $779$~cm$^{-1}$ against $754$~cm$^{-1}$ for PBE, and the LO--TO splitting appears as a discontinuity at $\Gamma$.

Table~\ref{tab:BTO_resp} lists the dielectric, Born-charge and relaxed-ion elastic and piezoelectric constants, with $z$ along the rhombohedral $[111]$ axis.
The soft polar modes give a large static permittivity, $\varepsilon_0^{xx}=39.8$ (PBE) and $45.4$ (r2SCAN), against $\varepsilon_\infty\simeq5$--$6$.
The in-plane Born effective charge of Ti, $6.2$--$6.3$, is far above its nominal ionic charge of $4$, and the piezoelectric constants $e^{33}$ and $e^{15}$ are more than twice those of AlN.
As internal consistency checks, all components are finite, as expected for a stable phase, $C^{66}=(C^{11}-C^{12})/2$ holds to the precision shown, and the Voigt bulk moduli ($95.8$ and $115.5$~GPa) are within $1\%$ and $3\%$ of the bulk moduli from the geometry optimisations ($95.0$ and $112.1$~GPa).

\begin{table*}
\centering
\begin{tabular}{@{}lrrrrrr@{}}
\toprule
 & $\varepsilon_\infty^{xx}$ & $\varepsilon_\infty^{zz}$ & $\varepsilon_0^{xx}$ & $\varepsilon_0^{zz}$ & $Z^{*}_{\text{Ti}}$ $xx$ & $Z^{*}_{\text{Ti}}$ $zz$ \\ \midrule
PBE    & 5.68 & 5.06 & 39.8 & 21.6 & 6.17 & 4.87 \\
r2SCAN & 5.34 & 4.87 & 45.4 & 23.6 & 6.28 & 5.22 \\ \bottomrule
\end{tabular}

\vspace{1ex}
\begin{tabular}{@{}lrrrrrrrrrr@{}}
\toprule
 & $C^{11}$ & $C^{12}$ & $C^{13}$ & $C^{33}$ & $C^{44}$ & $C^{15}$ & $C^{66}$ & $e^{33}$ & $e^{15}$ & $B$ \\ \midrule
PBE    & 224.4 & 60.7 & 23.3 & 198.7 & 31.4 & $-42.2$ & 81.8 & 3.25 & 3.67 & 95.8 \\
r2SCAN & 262.2 & 72.1 & 31.5 & 244.5 & 41.2 & $-47.1$ & 95.1 & 3.47 & 4.22 & 115.5 \\ \bottomrule
\end{tabular}
\caption{Dielectric constants and Ti Born effective charge (top), and relaxed-ion elastic constants (GPa), piezoelectric constants (C$/\text{m}^{2}$) and Voigt bulk modulus $B$ (bottom), of $R3m$ BaTiO$_3$ in the hexagonal setting with $z$ along $[111]$. A selection of components is shown.}
\label{tab:BTO_resp}
\end{table*}

Experimental values of these constants for the rhombohedral phase are not available; the full experimental tensor sets, such as that of Ref.~\cite{PhysRevB.50.5941}, are for the room-temperature tetragonal phase.
Table~\ref{tab:BTO_xcheck} therefore compares our results with an independent r2SCAN DFPT calculation based on algorithmic differentiation \cite{Ploumhans2026}, and with the hybrid-functional PBE0 results of Ref.~\cite{Mahmoud_BaTiO3_PBE0}, which Ref.~\cite{Ploumhans2026} uses as its reference.
Our r2SCAN results agree with those of Ref.~\cite{Ploumhans2026} to within $0.2\%$ in the lattice parameter and within $3$~GPa in every elastic constant, and the remaining differences are largest for the static dielectric constant ($6\%$ in $\varepsilon_0^{xx}$).
Both calculations generate the r2SCAN pseudopotentials with a modified functional (rSCAN here), in different ways, and Ref.~\cite{Ploumhans2026} used a smaller $8\times8\times8$ $\vec{k}$-point grid; we attribute the differences to these choices.
Compared with PBE0, our r2SCAN agrees to within $1$~GPa in $C^{12}$, $C^{13}$ and $C^{14}$ and to within $3$~GPa in $C^{44}$, and is $20$, $13$ and $9$~GPa lower in $C^{11}$, $C^{33}$ and $C^{66}$, whereas PBE is $58$, $59$ and $22$~GPa lower in those three.
The agreement with an implementation that obtains the XC derivatives by algorithmic differentiation is a check of the analytic meta-GGA terms that is independent of finite differences.

\begin{table*}
\centering
\resizebox{\textwidth}{!}{%
\begin{tabular}{@{}lrrrrrrrrrrrrrr@{}}
\toprule
 & $a$ (\AA) & $\alpha$ ($^{\circ}$) & $C^{11}$ & $C^{12}$ & $C^{13}$ & $C^{14}$ & $C^{33}$ & $C^{44}$ & $C^{66}$ & $\varepsilon_\infty^{xx}$ & $\varepsilon_\infty^{zz}$ & $\varepsilon_0^{xx}$ & $\varepsilon_0^{zz}$ \\ \midrule
PBE (this work)      & 4.0641 & 89.71 & 224 & 61 & 23 & $-42$ & 199 & 31 & 82 & 5.68 & 5.06 & 39.8 & 21.6 \\
r2SCAN (this work)   & 4.0254 & 89.80 & 262 & 72 & 32 & $-47$ & 245 & 41 & 95 & 5.34 & 4.87 & 45.4 & 23.6 \\
r2SCAN \cite{Ploumhans2026} & 4.019 & 89.80 & 262 & 73 & 33 & $-46$ & 242 & 41 & 95 & 5.39 & 4.92 & 48.4 & 24.6 \\
PBE0 \cite{Mahmoud_BaTiO3_PBE0} & 4.010 & 89.80 & 282 & 73 & 31 & $-47$ & 258 & 44 & 104 & -- & -- & -- & -- \\ \bottomrule
\end{tabular}%
}
\caption{Lattice parameter, rhombohedral angle, relaxed-ion elastic constants (GPa) and dielectric constants of $R3m$ BaTiO$_3$ from our PBE and r2SCAN calculations, an r2SCAN calculation by algorithmic differentiation \cite{Ploumhans2026}, and PBE0 calculations \cite{Mahmoud_BaTiO3_PBE0} as tabulated in Ref.~\cite{Ploumhans2026}. The shear coefficient listed as $C^{14}$ is $C^{15}$ in the axis setting of Table~\ref{tab:BTO_resp}. Ref.~\cite{Ploumhans2026} gives odd-index tensor components relative to its own choice of polarisation direction; all signs here are in our setting.}
\label{tab:BTO_xcheck}
\end{table*}

\section{Conclusions}\label{conclusions}
We have derived the additional terms that meta-GGA functionals introduce into DFPT for a generic perturbation, both commensurate with the cell and incommensurate with wave-vector $\vec{q}$.
The new ingredients are the first-order kinetic energy density; the response of the differential operator $-\tfrac12\nabla\cdot\mathcal{V}_\tau\nabla$, whose coefficient responds through $\rho$, $\nabla\rho$ and $\tau$ together; the core kinetic energy density and the kinetic-energy-density term of the pseudopotential; and, for incommensurate perturbations, the $\vec{k}$ and $\vec{k}+\vec{q}$ shifts of the gradient operators acting on cell-periodic functions.

The r2SCAN implementation in \textsc{castep-v27} reproduces finite differences for elastic constants to within $0.09$~GPa, the internal-strain and piezoelectric tensors, Born effective charges to within $0.0014\,e$, and zone-centre phonons to within $0.12$~cm$^{-1}$.
This is the same level of agreement as for PBE, used as a benchmark of the agreement to be expected; the larger differences of $0.7$~GPa in three relaxed-ion elastic constants of AlN with PBE come from noise in the finite-strain forces, and fall below $0.03$~GPa when those forces are converged.
Phonons at incommensurate wave-vectors in silicon agree to within $0.8$~cm$^{-1}$ ($0.9$~cm$^{-1}$ for the PBE benchmark), a residual we attribute to the different $\vec{k}$-point sets of the finite-displacement supercells.
The electric-field response is verified through the Born effective charges and piezoelectric constants, which agree between DFPT and finite differences; the dielectric tensors themselves have no finite-difference reference, and for BaTiO$_3$ agree with an independent calculation.

With r2SCAN the elastic constants of silicon and AlN are closer to experiment than with PBE and comparable to those of the hybrid functional HSE, and for silicon they agree with an independent r2SCAN calculation.
For rhombohedral BaTiO$_3$, r2SCAN reduces the error in the lattice parameter from $1.5\%$ to $0.5\%$, and its elastic and dielectric constants agree with an independent r2SCAN DFPT implementation based on algorithmic differentiation, which checks the analytic terms independently of finite differences.

The analytic treatment of incommensurate perturbations gives meta-GGA phonon dispersions from primitive-cell calculations, as shown for silicon and BaTiO$_3$, and provides the first-order Hamiltonian from which electron-phonon coupling can be obtained.
The same route is expected to extend to ultrasoft and projector-augmented-wave pseudopotentials.

\begin{acknowledgments}
BD acknowledges financial support from EPSRC via a DTP studentship (grant EP/\allowbreak T518025/\allowbreak 1) and PJH was supported by an EPSRC Research Software Engineer Fellowship (grant EP/\allowbreak R025770/\allowbreak 1), with additional funding from the UK Car-Parrinello High End Compute Consortium (UKCP; EPSRC grant EP/\allowbreak X035891/\allowbreak 1).
\end{acknowledgments}

\section*{Author Contributions}
Ben Durham: Investigation (lead); Methodology (lead); Software (lead); Visualisation (lead); Writing – original draft (lead); Writing – review \& editing (equal).
Matt Probert: Supervision (equal); Writing – review \& editing (equal).
Phil Hasnip:  Conceptualisation (lead); Funding acquisition (lead); Supervision (equal); Writing – review \& editing (equal).

\section*{Conflicts of Interest}
The authors declare no conflicts of interest.

\section*{Corresponding author}
Correspondence to Phil Hasnip (phil.hasnip@york.ac.uk) 


\bibliographystyle{apsrev4-2}
\bibliography{library}

\end{document}


\sloppy

\title{Supplemental Material for\\ ``Density functional perturbation theory for meta-GGA functionals: commensurate and incommensurate perturbations''}

\author{Ben Durham}
\affiliation{School of Physics, Engineering and Technology, University of York, Heslington, York YO10 5DD, United Kingdom}
\author{Matt I. J. Probert}
\affiliation{School of Physics, Engineering and Technology, University of York, Heslington, York YO10 5DD, United Kingdom}
\author{Phil J. Hasnip}
\affiliation{School of Physics, Engineering and Technology, University of York, Heslington, York YO10 5DD, United Kingdom}

\date{\today}
\maketitle

\section{Introduction and conventions}\label{sec:si-intro}

This Supplemental Material gives the perturbation-specific expressions that are omitted from the main text.
The main text treats a generic perturbation $\lambda$ that does not deform the cell.
Here we give (i) the additional terms that arise when the perturbation changes the cell volume or the gradient operator, i.e.\ for strain (Secs.~\ref{sec:si-strain-geometry}--\ref{sec:si-strain-energy}); (ii) the derivatives of the core densities and of the external $\tau$ potential under atomic displacements, including incommensurate displacements (Sec.~\ref{sec:si-displacement}); (iii) the additional terms for electric fields (Sec.~\ref{sec:si-efield}); and (iv) the first-order XC potentials for spin-polarised systems (Sec.~\ref{sec:si-spin}).
Sections~\ref{sec:si-validation}--\ref{sec:si-btotet} give a numerical check of the strain expressions, additional verification data for AlN (including the precision of the finite-strain reference) and silicon, and results for tetragonal BaTiO$_3$.
We use the notation of the main text throughout.
In particular $\partial/\partial\lambda$ denotes the explicit derivative taken at fixed Kohn-Sham states, $\dd/\dd\lambda$ denotes the full derivative, repeated Cartesian indices $\nu,\zeta,\gamma$ are summed, and $\rhot=\rho+\rhoc$, $\taut=\tau+\tauc$ are the total densities.
All strains are symmetric, as in the calculation of stress and elastic constants.
The explicit second derivatives with respect to strain are given in the form obtained by re-differentiating the first-order expressions, which differs from the second derivative of the energy with respect to additive strain by a term in the total stress; the relation is given in Sec.~\ref{sec:si-convention}.
Equation numbers without a prefix refer to the main text.

\section{Strain: geometry of the reduced-coordinate formulation}\label{sec:si-strain-geometry}

We follow the metric-tensor (reduced-coordinate) formulation of Hamann \textit{et al.} \cite{DFPT_Strain,DFPT_strain_GGA}, in which the Kohn-Sham states are defined on a fixed domain in reduced coordinates, so that the boundary conditions and normalisation are independent of strain, and the strain enters only through the metric.
Throughout, the strain is symmetric, $\eta_{\alpha\beta}=\eta_{\beta\alpha}$, as is always the case for the calculation of stress and elastic constants.
Real-space and reciprocal-space vectors then transform as
\begin{equation}
  \vec{r}\to\brac{\mathbb{1}+\eta}\vec{r}, \qquad \vec{G}\to\brac{\mathbb{1}+\eta}^{-1}\vec{G},
  \label{eq:si-strain-map}
\end{equation}
which leaves $\vec{G}\cdot\vec{r}$ invariant, and the atoms keep fixed reduced coordinates.
The gradient operator transforms like $\vec{G}$.
For any quantity extended to a general strain matrix, the derivative with respect to $\eta_{\alpha\beta}$ is understood as the derivative along the symmetric direction, $\partial/\partial\eta_{\alpha\beta}\equiv\frac12\brac{\partial/\partial\eta_{\alpha\beta}+\partial/\partial\eta_{\beta\alpha}}$.
The derivatives needed are, evaluated at zero strain,
\begin{align}
  \frac{\partial\nabla^\gamma}{\partial\eta_{\alpha\beta}} &= -\tfrac12\brac{\kd{\beta}{\gamma}\nabla^\alpha+\kd{\alpha}{\gamma}\nabla^\beta},
  \label{eq:si-dnabla}\\
  \frac{\partial^2\nabla^\gamma}{\partial\eta_{\alpha\beta}\partial\eta_{\alpha'\beta'}} &=
  \tfrac14\Big[\kd{\gamma}{\alpha}\brac{\kd{\beta}{\alpha'}\nabla^{\beta'}+\kd{\beta}{\beta'}\nabla^{\alpha'}}
  + \kd{\gamma}{\beta}\brac{\kd{\alpha}{\alpha'}\nabla^{\beta'}+\kd{\alpha}{\beta'}\nabla^{\alpha'}}\Big],
  \label{eq:si-d2nabla}\\
  \frac{\partial\Omega}{\partial\eta_{\alpha\beta}} &= \kd{\alpha}{\beta}\,\Omega,
  \qquad
  \frac{\partial^2\Omega}{\partial\eta_{\alpha\beta}\partial\eta_{\alpha'\beta'}} =
  \kd{\alpha}{\beta}\kd{\alpha'}{\beta'}\,\Omega,
  \label{eq:si-dOmega}\\
  \frac{\partial\Omega^{-1}}{\partial\eta_{\alpha\beta}} &= -\kd{\alpha}{\beta}\,\Omega^{-1},
  \qquad
  \frac{\partial^2\Omega^{-1}}{\partial\eta_{\alpha\beta}\partial\eta_{\alpha'\beta'}} =
  \kd{\alpha}{\beta}\kd{\alpha'}{\beta'}\,\Omega^{-1},
  \label{eq:si-dOmegainv}
\end{align}
and, for the modulus of a reciprocal-lattice vector,
\begin{align}
  \frac{\partial\mod{\vec{G}}}{\partial\eta_{\alpha\beta}} &= -\frac{G^\alpha G^\beta}{\mod{\vec{G}}},
  \label{eq:si-dG}\\
  \frac{\partial^2\mod{\vec{G}}}{\partial\eta_{\alpha\beta}\partial\eta_{\alpha'\beta'}} &=
  \frac{1}{2\mod{\vec{G}}}\Big(\kd{\alpha}{\alpha'}G^{\beta}G^{\beta'} + \kd{\alpha}{\beta'}G^{\beta}G^{\alpha'} + \kd{\beta}{\alpha'}G^{\alpha}G^{\beta'} \nonumber\\
  &\qquad\qquad + \kd{\beta}{\beta'}G^{\alpha}G^{\alpha'}\Big)
  - \frac{G^\alpha G^\beta G^{\alpha'} G^{\beta'}}{\mod{\vec{G}}^3}.
  \label{eq:si-d2G}
\end{align}
\subsection{Convention for the second derivatives}\label{sec:si-convention}
The second derivatives in Eqs.~\eqref{eq:si-d2nabla}--\eqref{eq:si-d2G}, and those that follow from them, are obtained by differentiating the first-derivative expressions again, with $\vec{G}$, $\nabla$ and $\Omega$ the quantities of the strained cell.
They are therefore the derivatives of the stress with respect to a further strain applied to the strained cell, rather than the second derivatives of the energy with respect to the additive strain $\brac{\mathbb{1}+\eta}$ of Eq.~\eqref{eq:si-strain-map}.
The two differ, for any quantity $O$ that depends on strain, by terms in its first derivatives,
\begin{align}
  \frac{\partial^2 O}{\partial\eta_{\alpha\beta}\partial\eta_{\alpha'\beta'}}\bigg|_{\text{additive}}
  = \frac{\partial^2 O}{\partial\eta_{\alpha\beta}\partial\eta_{\alpha'\beta'}}\bigg|_{\text{Eqs.~\eqref{eq:si-d2nabla}--\eqref{eq:si-d2G}}}
  - \tfrac14\Big[&\kd{\alpha}{\alpha'}\frac{\partial O}{\partial\eta_{\beta\beta'}} + \kd{\alpha}{\beta'}\frac{\partial O}{\partial\eta_{\beta\alpha'}} \nonumber\\
  &+ \kd{\beta}{\alpha'}\frac{\partial O}{\partial\eta_{\alpha\beta'}} + \kd{\beta}{\beta'}\frac{\partial O}{\partial\eta_{\alpha\alpha'}}\Big],
  \label{eq:si-convention}
\end{align}
which for $\Omega$, $\mod{\vec{G}}$ and $\nabla$ reproduces the finite-strain results
\begin{equation*}
  \frac{\partial^2\Omega}{\partial\eta_{\alpha\beta}\partial\eta_{\alpha'\beta'}}=\Omega\brac{\kd{\alpha}{\beta}\kd{\alpha'}{\beta'}-\tfrac12\brac{\kd{\alpha}{\alpha'}\kd{\beta}{\beta'}+\kd{\alpha}{\beta'}\kd{\beta}{\alpha'}}},
\end{equation*}
the corresponding $\Omega^{-1}$ result with a plus sign, and an 8-term $\partial^2\nabla^\gamma$ and a $3/\brac{4\mod{\vec{G}}}$ coefficient in Eq.~\eqref{eq:si-d2G}.
Every second derivative that enters the energy depends on the strain only through such building blocks, and is linear in their second derivatives, so Eq.~\eqref{eq:si-convention} holds for the energy as a whole.
Using the Hellmann--Feynman result that $\partial E/\partial\eta_{\alpha\beta}=\Omega\sigma_{\alpha\beta}$ is given by the stress, the elastic constants of the additive-strain convention are
\begin{align}
  C^{\alpha\beta\alpha'\beta'} = {}& C^{\alpha\beta\alpha'\beta'}_{\text{naive}} \nonumber\\ & - \tfrac14\brac{\sigma_{\alpha\alpha'}\kd{\beta}{\beta'} + \sigma_{\alpha\beta'}\kd{\beta}{\alpha'} + \sigma_{\beta\alpha'}\kd{\alpha}{\beta'} + \sigma_{\beta\beta'}\kd{\alpha}{\alpha'}},
  \label{eq:si-C-correction}
\end{align}
where $C_{\text{naive}}$ is obtained with the expressions of this Supplemental Material, $C=\Omega^{-1}\partial^2E/\partial\eta\partial\eta'$, and $\sigma_{\alpha\beta}=\Omega^{-1}\partial E/\partial\eta_{\alpha\beta}$ is the total stress.
The correction vanishes for a reference cell at zero stress, and otherwise needs only the total stress.
All second derivatives of the strain must use the same convention, for every term of the energy, for Eq.~\eqref{eq:si-C-correction} to apply.
We have checked Eq.~\eqref{eq:si-convention} for the XC energy with the rSCAN functional (Sec.~\ref{sec:si-validation}).

The expressions in this Supplemental Material follow the convention of Hamann \textit{et al.} \cite{DFPT_Strain}, whose second derivatives of the metric tensors, Eqs.~(27) and (28) of that work, and of the volume, Eq.~(29), are obtained by differentiating the first derivatives again; they are written there for a general strain matrix, and our expressions are their symmetric counterparts.
Hamann \textit{et al.}\ define $C^{*}_{\alpha\beta,\gamma\delta}=\Omega^{-1}\partial^2E/\partial\eta_{\alpha\beta}\partial\eta_{\gamma\delta}$ with these derivatives (their Eq.~(31)), and verify it numerically against $\Omega^{-1}\partial\brac{\Omega\sigma_{\alpha\beta}}/\partial\eta_{\gamma\delta}$ evaluated from the stresses of strained cells, in agreement with the interpretation above.
The conventional elastic tensor, $C^{\alpha\beta\alpha'\beta'}=\partial\sigma_{\alpha'\beta'}/\partial\eta_{\alpha\beta}$, then follows from their Eq.~(32),
\begin{equation}
  C^{\alpha\beta\alpha'\beta'} = C^{\alpha\beta\alpha'\beta'}_{\text{naive}} - \kd{\alpha}{\beta}\,\sigma_{\alpha'\beta'} ,
  \label{eq:si-C-Hamann}
\end{equation}
which, like Eq.~\eqref{eq:si-C-correction}, vanishes at zero stress, and which violates the Voigt symmetry in the presence of stress.
The elastic constants reported in the main text are computed without these stress-dependent terms; at the relaxed geometries used, the stress is zero to within the small residual stress of the geometry optimisation, so the terms are negligible.
The mixed strain--displacement derivatives need no such correction.
Only one derivative acts on the cell, and the displacement $u_{I\gamma}$ is a Cartesian displacement of the atom in the strained cell, so that $\partial E/\partial u_{I\gamma}$ is the force on the strained cell and $\partial^2E/\partial\eta_{\alpha\beta}\partial u_{I\gamma}$ is its derivative with respect to strain.
If instead the displacement were defined in the unstrained cell and carried with the strain, as for the reduced atomic coordinates $\tilde{\tau}_{\kappa i}$ in which Hamann \textit{et al.}\ \cite{DFPT_Strain} take their mixed derivatives, the mixed derivative would contain additional terms proportional to the forces, which vanish for a relaxed structure.

\section{Explicit strain derivatives of the densities}\label{sec:si-strain-densities}

\subsection{Valence densities}
At fixed Kohn-Sham states the valence charge density depends on strain only through the prefactor $\Omega^{-1}$, so from Eq.~\eqref{eq:si-dOmegainv},
\begin{align}
  \frac{\partial\rhov}{\partial\eta_{\alpha\beta}} &= -\kd{\alpha}{\beta}\,\rhov,
  \qquad
  \frac{\partial^2\rhov}{\partial\eta_{\alpha\beta}\partial\eta_{\alpha'\beta'}} = \kd{\alpha}{\beta}\kd{\alpha'}{\beta'}\,\rhov.
\end{align}
The kinetic energy density also depends on the gradient operator. It is convenient to define the symmetric tensor
\begin{equation}
  \tau^{\alpha\beta}\posr = \frac12\,\Omega^{-1}\sum_{b,\vec{k}}w_{\vec{k}}f_{b\vec{k}}\,\mathrm{Re}\sqbrac{\brac{\nabla^\alpha\psi_{b\vec{k}}\posr}^*\nabla^\beta\psi_{b\vec{k}}\posr},
  \qquad \tau^{\gamma\gamma}=\tauv ,
  \label{eq:si-tau-tensor}
\end{equation}
whose trace is the kinetic energy density.
From Eqs.~\eqref{eq:si-dnabla}--\eqref{eq:si-dOmegainv},
\begin{align}
  \frac{\partial\tauv}{\partial\eta_{\alpha\beta}} &= -\kd{\alpha}{\beta}\,\tauv - 2\tau^{\alpha\beta},
  \label{eq:si-dtau}\\
  \frac{\partial^2\tauv}{\partial\eta_{\alpha\beta}\partial\eta_{\alpha'\beta'}} &=
  \kd{\alpha}{\beta}\kd{\alpha'}{\beta'}\tauv
  + 2\kd{\alpha}{\beta}\tau^{\alpha'\beta'} + 2\kd{\alpha'}{\beta'}\tau^{\alpha\beta} \nonumber\\
  &\quad + \kd{\alpha}{\alpha'}\tau^{\beta\beta'} + \kd{\alpha}{\beta'}\tau^{\beta\alpha'} + \kd{\beta}{\alpha'}\tau^{\alpha\beta'} + \kd{\beta}{\beta'}\tau^{\alpha\alpha'}.
  \label{eq:si-d2tau}
\end{align}
The explicit derivative of the gradient of the density is
\begin{equation}
  \frac{\partial\brac{\nabla^\nu\rhot}}{\partial\eta_{\alpha\beta}} = \nabla^\nu\frac{\partial\rhot}{\partial\eta_{\alpha\beta}} - \tfrac12\brac{\kd{\beta}{\nu}\nabla^\alpha\rhot + \kd{\alpha}{\nu}\nabla^\beta\rhot} ,
\end{equation}
where the explicit derivative of $\rhot$ is given below.
In all of the expressions below that contain $\partial\nabla^\nu/\partial\lambda$, this operator acts on the function to its right, e.g.\ $\brac{\partial\nabla^\nu/\partial\eta_{\alpha\beta}}\rhot=-\tfrac12\brac{\kd{\beta}{\nu}\nabla^\alpha\rhot+\kd{\alpha}{\nu}\nabla^\beta\rhot}$.

\subsection{Core densities and the external $\tau$ potential}
The core densities $\rhoc,\tauc$ and the local potential $V^{\text{ext}}_\tau$ share the structure-factor form
\begin{equation}
  C_w\posr = \Omega^{-1}\sum_I\sum_{\vec{G}}w_I\brac{\mod{\vec{G}}}\,\mathrm{e}^{-\mathrm{i}\vec{G}\cdot\vec{R}_I}\mathrm{e}^{\mathrm{i}\vec{G}\cdot\vec{r}},
  \label{eq:si-structure-factor}
\end{equation}
with $w_I=\rho_{\text{c},I}$, $\tau_{\text{c},I}$ or $v_{\tau,I}$ respectively, tabulated on a radial reciprocal-space grid.
Under strain the phase $\vec{G}\cdot\brac{\vec{r}-\vec{R}_I}$ is invariant and the strain dependence is carried by $\Omega^{-1}$ and $\mod{\vec{G}}$.
Writing $q_{\alpha\beta}=\partial\mod{\vec{G}}/\partial\eta_{\alpha\beta}$ and $q_{\alpha\beta,\alpha'\beta'}=\partial^2\mod{\vec{G}}/\partial\eta_{\alpha\beta}\partial\eta_{\alpha'\beta'}$ from Eqs.~\eqref{eq:si-dG}--\eqref{eq:si-d2G},
\begin{align}
  \frac{\partial C_w}{\partial\eta_{\alpha\beta}} &= -\kd{\alpha}{\beta}C_w + \Omega^{-1}\sum_I\sum_{\vec{G}}w_I'\,q_{\alpha\beta}\,\mathrm{e}^{-\mathrm{i}\vec{G}\cdot\brac{\vec{R}_I-\vec{r}}}, \label{eq:si-dC}\\
  \frac{\partial^2 C_w}{\partial\eta_{\alpha\beta}\partial\eta_{\alpha'\beta'}} &=
  \Omega^{-1}\sum_I\sum_{\vec{G}}\Big[\kd{\alpha}{\beta}\kd{\alpha'}{\beta'}\,w_I
  - \kd{\alpha}{\beta}\,w_I'\,q_{\alpha'\beta'} \nonumber\\
  &\qquad - \kd{\alpha'}{\beta'}\,w_I'\,q_{\alpha\beta}
  + w_I''\,q_{\alpha\beta}q_{\alpha'\beta'} + w_I'\,q_{\alpha\beta,\alpha'\beta'}\Big]\mathrm{e}^{-\mathrm{i}\vec{G}\cdot\brac{\vec{R}_I-\vec{r}}},
  \label{eq:si-d2C}
\end{align}
where primes denote derivatives of $w_I$ with respect to $\mod{\vec{G}}$.
These expressions give $\partial\rhoc/\partial\eta_{\alpha\beta}$, $\partial\tauc/\partial\eta_{\alpha\beta}$ and $\partial V_\tau^{\text{ext}}/\partial\eta_{\alpha\beta}$ and their second derivatives.
The explicit derivatives of the total densities are then
$\partial\rhot/\partial\eta_{\alpha\beta}=\partial\rhov/\partial\eta_{\alpha\beta}+\partial\rhoc/\partial\eta_{\alpha\beta}$, and likewise for $\taut$ and for the second derivatives.
The radial derivatives $w_I',w_I''$ are evaluated from the interpolation of the tabulated form factors, and their accuracy limits that of the strain derivatives.

\section{Strain terms in the first-order operators}\label{sec:si-strain-operators}

\subsection{External $\tau$ operator and XC operator}
For a perturbation that changes the gradient operator, the first-order $\tau$-dependent operators acquire two further terms,
\begin{align}
  \frac{\dd \PE{ext}_{\tau}}{\dd\lambda} &= -\half\Bigg[
  \brac{\frac{\partial\nabla}{\partial\lambda}}\cdot\brac{V^{\text{ext}}_\tau\nabla}
  + \nabla\cdot\brac{\frac{\partial V^{\text{ext}}_\tau}{\partial\lambda}\nabla}
  + \nabla\cdot\brac{V^{\text{ext}}_\tau\frac{\partial\nabla}{\partial\lambda}}\Bigg],
  \label{eq:si-ext-op}\\
  \frac{\dd \PE{XC}}{\dd\lambda} &= \frac{\dd V^{\text{XC}}_\rho}{\dd\lambda}
  - \half\Bigg[
  \brac{\frac{\partial\nabla}{\partial\lambda}}\cdot\brac{V^{\text{XC}}_\tau\nabla} \nonumber\\
  &\qquad\quad + \nabla\cdot\brac{\frac{\dd V^{\text{XC}}_\tau}{\dd\lambda}\nabla}
  + \nabla\cdot\brac{V^{\text{XC}}_\tau\frac{\partial\nabla}{\partial\lambda}}\Bigg],
  \label{eq:si-xc-op}
\end{align}
in place of Eqs.~\eqref{eq:mgga_pot_ext_deriv} and \eqref{eq:xc_pot_op_deriv_general}.
For a strain $\lambda=\eta_{\alpha\beta}$, Eq.~\eqref{eq:si-dnabla} gives for the terms containing $\partial\nabla/\partial\lambda$
\begin{equation}
  -\half\Big[\brac{\frac{\partial\nabla}{\partial\eta_{\alpha\beta}}}\cdot\brac{\mathcal{V}\nabla}+\nabla\cdot\brac{\mathcal{V}\frac{\partial\nabla}{\partial\eta_{\alpha\beta}}}\Big]
  = \half\brac{\nabla^\alpha\,\mathcal{V}\,\nabla^\beta+\nabla^\beta\,\mathcal{V}\,\nabla^\alpha},
  \label{eq:si-op-strain}
\end{equation}
with $\mathcal{V}=V^{\text{ext}}_\tau$ or $V^{\text{XC}}_\tau$.
In the plane-wave basis its matrix elements are
\begin{align}
  &\mel{\vec{k}+\vec{G}}{\half\brac{\nabla^\alpha\mathcal{V}\nabla^\beta+\nabla^\beta\mathcal{V}\nabla^\alpha}}{\vec{k}+\vec{G}'} \nonumber\\
  &\qquad = -\half\sqbrac{\brac{\vec{k}+\vec{G}}_\alpha\brac{\vec{k}+\vec{G}'}_\beta + \brac{\vec{k}+\vec{G}}_\beta\brac{\vec{k}+\vec{G}'}_\alpha} \nonumber\\
  &\qquad\qquad\times\widetilde{\mathcal{V}}\brac{\vec{G}-\vec{G}'} ,
\end{align}
which is the strain derivative of the matrix element $\half\brac{\vec{k}+\vec{G}}\cdot\brac{\vec{k}+\vec{G}'}\widetilde{\mathcal{V}}\brac{\vec{G}-\vec{G}'}$ of the unstrained operator, with
\begin{equation}
  \frac{\partial\brac{\vec{k}+\vec{G}}^\gamma}{\partial\eta_{\alpha\beta}}=-\tfrac12\brac{\kd{\beta}{\gamma}\brac{\vec{k}+\vec{G}}^\alpha+\kd{\alpha}{\gamma}\brac{\vec{k}+\vec{G}}^\beta}.
\end{equation}

\subsection{Gradient-operator term in the first-order XC potential}
For the same reason, Eq.~\eqref{eq:mgga_pot_rho_deriv} has an additional term, and the gradient of the total density must be differentiated with the product rule.
The full expression is
\begin{align}
  \frac{\dd V^{\text{XC}}_{\rho}}{\dd\lambda} = {}&
  \brac{\text{right-hand side of Eq.~\eqref{eq:mgga_pot_rho_deriv}}}
  - \brac{\frac{\partial\nabla^\nu}{\partial\lambda}}\brac{\frac{\partial f^{\text{XC}}}{\partial\mod{\nabla\rhot}}\frac{\nabla^\nu\rhot}{\mod{\nabla\rhot}}},
  \label{eq:si-dVrho}
\end{align}
with
\begin{equation}
  \frac{\dd\brac{\nabla^\nu\rhot}}{\dd\lambda} = \nabla^\nu\brac{\frac{\dd\rhot}{\dd\lambda}} + \brac{\frac{\partial\nabla^\nu}{\partial\lambda}}\rhot .
  \label{eq:si-dgradrho}
\end{equation}
The operator $\partial\nabla^\nu/\partial\lambda$ in the last term of Eq.~\eqref{eq:si-dVrho} acts on the product in brackets.
For a strain, writing $X^\nu=\brac{\partial f^{\text{XC}}/\partial\mod{\nabla\rhot}}\nabla^\nu\rhot/\mod{\nabla\rhot}$, this term is $+\tfrac12\brac{\nabla^\alpha X^\beta+\nabla^\beta X^\alpha}$, and Eq.~\eqref{eq:si-dgradrho} gives $\dd\brac{\nabla^\nu\rhot}/\dd\eta_{\alpha\beta}=\nabla^\nu\brac{\dd\rhot/\dd\eta_{\alpha\beta}}-\tfrac12\brac{\kd{\beta}{\nu}\nabla^\alpha\rhot+\kd{\alpha}{\nu}\nabla^\beta\rhot}$.
Equation~\eqref{eq:mgga_pot_tau_deriv} for $\dd V^{\text{XC}}_\tau/\dd\lambda$ is unchanged, provided Eq.~\eqref{eq:si-dgradrho} is used for $\dd\brac{\nabla^\zeta\rhot}/\dd\lambda$.

\section{Strain terms in the energy derivatives}\label{sec:si-strain-energy}

\subsection{First derivatives (stress)}
Retaining the volume and gradient-operator terms, the first derivative of the XC energy, Eq.~\eqref{eq:XC_first_deriv}, becomes
\begin{align}
  \frac{\partial E^{\text{XC}}}{\partial\lambda} = {}&
  \frac{\partial\Omega}{\partial\lambda}\frac{1}{N_{\text{p}}}\sum_i^{N_{\text{p}}} f^{\text{XC}} \nonumber\\
  & + \frac{\Omega}{N_{\text{p}}}\sum_i^{N_{\text{p}}}\bigg[
  V^{\text{XC}}_{\rho}\frac{\partial\rhot}{\partial\lambda} +
  V^{\text{XC}}_{\tau}\frac{\partial\taut}{\partial\lambda} +
  \frac{\partial f^{\text{XC}}}{\partial\mod{\nabla\rhot}}\frac{\nabla^\nu\rhot}{\mod{\nabla\rhot}}\brac{\frac{\partial\nabla^\nu}{\partial\lambda}}\rhot
  \bigg],
  \label{eq:si-XC-first}
\end{align}
where the third term in the bracket is $-\brac{\partial f^{\text{XC}}/\partial\mod{\nabla\rhot}}\nabla^\alpha\rhot\nabla^\beta\rhot/\mod{\nabla\rhot}$ for $\lambda=\eta_{\alpha\beta}$, and the second line was obtained by integrating the term in $\nabla^\nu\brac{\partial\rhot/\partial\lambda}$ by parts onto $V^{\text{XC}}_\rho$ within the sum over the periodic grid.

\subsection{External $\tau$ energy}
The energy of the external $\tau$ term is evaluated, like the XC energy, as a sum over the real-space grid, $E^{\text{ext}}_\tau=\brac{\Omega/N_{\text{p}}}\sum_i V^{\text{ext}}_\tau\brac{\vec{r}_i}\,\tauv\brac{\vec{r}_i}$.
When the perturbations change the volume or the gradient operator, the second derivative is
\begin{align}
  \frac{\partial^2 E^{\text{ext}}_{\tau}}{\partial\lambda\partial\mu} = {}&
  \frac{\partial^2\Omega}{\partial\lambda\partial\mu}\,\frac{1}{N_{\text{p}}}\sum_i V^{\text{ext}}_{\tau}\tauv
  + \frac{\partial\Omega}{\partial\mu}\,\frac{1}{N_{\text{p}}}\sum_i\brac{
  \frac{\partial V^{\text{ext}}_{\tau}}{\partial\lambda}\tauv + V^{\text{ext}}_{\tau}\frac{\partial\tauv}{\partial\lambda}} \nonumber\\
  & + \frac{\partial\Omega}{\partial\lambda}\,\frac{1}{N_{\text{p}}}\sum_i\brac{
  \frac{\partial V^{\text{ext}}_{\tau}}{\partial\mu}\tauv + V^{\text{ext}}_{\tau}\frac{\partial\tauv}{\partial\mu}} \nonumber\\
  & + \frac{\Omega}{N_{\text{p}}}\sum_i\bigg[
  \frac{\partial^2 V^{\text{ext}}_{\tau}}{\partial\mu\partial\lambda}\tauv +
  \frac{\partial V^{\text{ext}}_{\tau}}{\partial\mu}\frac{\partial\tauv}{\partial\lambda} +
  \frac{\partial V^{\text{ext}}_{\tau}}{\partial\lambda}\frac{\partial\tauv}{\partial\mu} +
  V^{\text{ext}}_{\tau}\frac{\partial^2\tauv}{\partial\mu\partial\lambda}\bigg],
  \label{eq:si-ext-E2}
\end{align}
which for cell-preserving perturbations reduces to Eq.~\eqref{eq:ext_pot_tau_E2}.
For strain, the derivatives of $V^{\text{ext}}_\tau$ are given by Eqs.~\eqref{eq:si-dC}--\eqref{eq:si-d2C}, and those of $\tauv$ by Eqs.~\eqref{eq:si-dtau}--\eqref{eq:si-d2tau}.

\subsection{XC energy}
The general mixed second derivative of the XC energy, including the volume and gradient-operator terms, obtained by differentiating Eq.~\eqref{eq:si-XC-first} with respect to $\mu$, is
\begin{widetext}
\begin{align}
  \frac{\partial^2 E^{\text{XC}}}{\partial\lambda \partial\mu} = {}&
  \frac{\partial^2 \Omega}{\partial\lambda \partial\mu} \frac{1}{N_{\text{p}}} \sum_i^{N_{\text{p}}} f^{\text{XC}}
  + \frac{\partial\Omega}{\partial\mu} \frac{1}{N_{\text{p}}} \sum_i^{N_{\text{p}}}  \bigg [
  V^{\text{XC}}_{\rho} \frac{\partial \rhot}{\partial\lambda} +
  V^{\text{XC}}_{\tau} \frac{\partial \taut}{\partial\lambda} +
  \frac{\partial f^{\text{XC}}}{\partial \mod{\nabla \rhot}} \frac{\nabla^\nu \rhot}{\mod{\nabla \rhot}} \brac{\frac{\partial \nabla^\nu}{\partial\lambda}}\rhot
  \bigg ] \nonumber\\
  & + \frac{\partial\Omega}{\partial\lambda} \frac{1}{N_{\text{p}}} \sum_i^{N_{\text{p}}}  \bigg [
  V^{\text{XC}}_{\rho} \frac{\partial \rhot}{\partial\mu} +
  V^{\text{XC}}_{\tau} \frac{\partial \taut}{\partial\mu} +
  \frac{\partial f^{\text{XC}}}{\partial \mod{\nabla \rhot}} \frac{\nabla^\nu \rhot}{\mod{\nabla \rhot}} \brac{\frac{\partial \nabla^\nu}{\partial\mu}}\rhot
  \bigg ] \nonumber\\
  & + \frac{\Omega}{N_{\text{p}}} \sum_i^{N_{\text{p}}}  \Bigg [
  V^{\text{XC}}_{\rho} \frac{\partial^2 \rhot}{\partial\lambda \partial\mu} +
  V^{\text{XC}}_{\tau} \frac{\partial^2 \taut}{\partial\lambda \partial\mu} +
  \frac{\partial V^{\text{XC}}_{\rho}}{\partial\mu} \frac{\partial \rhot}{\partial\lambda} +
  \frac{\partial V^{\text{XC}}_{\tau}}{\partial\mu} \frac{\partial \taut}{\partial\lambda} \nonumber\\
  & \qquad + \bigg \{
  \frac{\partial^2 f^{\text{XC}}}{\partial \mod{\nabla \rhot}\partial \rhot} \frac{\partial \rhot}{\partial \mu} +
  \frac{\partial^2 f^{\text{XC}}}{\partial \mod{\nabla \rhot}\partial \taut} \frac{\partial \taut}{\partial \mu}
  \bigg\} \frac{\nabla^\nu \rhot}{\mod{\nabla \rhot}} \brac{\frac{\partial \nabla^\nu}{\partial\lambda}}\rhot \nonumber\\
  & \qquad +
  \brac{\frac{\partial^2 f^{\text{XC}}}{\partial \mod{\nabla\rhot}^2} \frac{\nabla^\nu\rhot \nabla^\zeta\rhot}{\mod{\nabla \rhot}^2}
  -     \frac{\partial   f^{\text{XC}}}{\partial \mod{\nabla\rhot} }  \frac{\nabla^\nu\rhot \nabla^\zeta\rhot}{\mod{\nabla \rhot}^3}
  } \frac{\partial\brac{\nabla^\zeta\rhot}}{\partial \mu} \brac{\frac{\partial \nabla^\nu}{\partial\lambda}}\rhot \nonumber\\
  & \qquad +
  \frac{\partial f^{\text{XC}}}{\partial \mod{\nabla \rhot}} \Bigg \{
  \frac{1}{\mod{\nabla \rhot}}\frac{\partial \brac{\nabla^\nu \rhot}}{\partial\mu}
  \brac{\frac{\partial \nabla^\nu}{\partial\lambda}}\rhot
  +
  \frac{\nabla^\nu \rhot}{\mod{\nabla \rhot}} \brac{\frac{\partial^2 \nabla^\nu}{\partial\lambda\partial\mu}}\rhot \nonumber\\
  & \qquad\qquad +
  \frac{\nabla^\nu \rhot}{\mod{\nabla \rhot}} \brac{\frac{\partial \nabla^\nu}{\partial\lambda}}\frac{\partial\rhot}{\partial\mu}
  \Bigg \}
  \Bigg ],
  \label{eq:si-XC-E2}
\end{align}
\end{widetext}
where $\partial V^{\text{XC}}_\rho/\partial\mu$ is Eq.~\eqref{eq:si-dVrho} and $\partial V^{\text{XC}}_\tau/\partial\mu$ is Eq.~\eqref{eq:mgga_pot_tau_deriv}, both with full derivatives replaced by explicit ones, $\partial\brac{\nabla^\nu\rhot}/\partial\mu=\nabla^\nu\brac{\partial\rhot/\partial\mu}+\brac{\partial\nabla^\nu/\partial\mu}\rhot$, and the terms in $\nabla^\nu\rhot\nabla^\zeta\rhot$ are outer products of the density gradient, contracted with $\partial\brac{\nabla^\zeta\rhot}/\partial\mu$ to give an object with index $\nu$.
The explicit second derivatives $\partial^2\rhot/\partial\lambda\partial\mu$ and $\partial^2\taut/\partial\lambda\partial\mu$ are given in Sec.~\ref{sec:si-strain-densities}, and the gradient-operator derivatives by Eqs.~\eqref{eq:si-dnabla} and \eqref{eq:si-d2nabla}.
Equation~\eqref{eq:si-XC-E2} reduces to Eq.~\eqref{eq:XC_mgga_E2_generic} when neither perturbation changes the volume or the gradient operator.
As for the GGA expressions of Hamann \textit{et al.}\ \cite{DFPT_strain_GGA}, Eq.~\eqref{eq:si-XC-E2} is not manifestly symmetric in $\lambda$ and $\mu$, but it is symmetric after the sums are evaluated; we have confirmed numerically that interchanging $\lambda$ and $\mu$ for pairs of strains changes it only at the level of rounding error.
For a functional that does not depend on $\tau$ it describes the same quantity as their Eqs.~(8)--(12), written in terms of $\mod{\nabla\rhot}$ rather than $\mod{\nabla\rhot}^2$.
For a pair of strains all the derivatives are those of Eqs.~\eqref{eq:si-dnabla}--\eqref{eq:si-d2C}.
For a strain $\mu$ and a perturbation $\lambda$ that does not change the cell, only the terms containing $\partial\Omega/\partial\mu$ and $\partial\nabla/\partial\mu$ survive in addition to those of the main text, and the mixed second derivatives of $\Omega$ and $\nabla$ vanish.

\section{Atomic displacements}\label{sec:si-displacement}

For a displacement $u_{I\alpha}$ of atom $I$, the explicit dependence of the energy functional on $\lambda$ enters only through the structure factors of Eq.~\eqref{eq:si-structure-factor}, i.e.\ through $\rhoc$, $\tauc$ and $V^{\text{ext}}_\tau$ (and the local and non-local pseudopotential terms, which are unchanged for a meta-GGA).
The valence densities, and the gradient operator and cell volume, are independent of $u_{I\alpha}$.
In the expressions of the main text, therefore, $\partial\rhot/\partial\lambda=\partial\rhoc/\partial\lambda$ and $\partial\taut/\partial\lambda=\partial\tauc/\partial\lambda$.

\subsection{Commensurate displacements}
Differentiating Eq.~\eqref{eq:si-structure-factor},
\begin{align}
  \frac{\partial C_w}{\partial u_{I\alpha}} &= -\mathrm{i}\,\Omega^{-1}\sum_{\vec{G}}G^\alpha\,w_I\brac{\mod{\vec{G}}}\,\mathrm{e}^{-\mathrm{i}\vec{G}\cdot\brac{\vec{R}_I-\vec{r}}},\\
  \frac{\partial^2 C_w}{\partial u_{I\alpha}\partial u_{J\beta}} &= -\kd{I}{J}\,\Omega^{-1}\sum_{\vec{G}}G^\alpha G^\beta\,w_I\brac{\mod{\vec{G}}}\,\mathrm{e}^{-\mathrm{i}\vec{G}\cdot\brac{\vec{R}_I-\vec{r}}},
\end{align}
and the mixed second derivatives of the XC and external $\tau$ energies follow from Eq.~\eqref{eq:XC_mgga_E2_generic} and Eq.~\eqref{eq:ext_pot_tau_E2} with $\partial\rhot/\partial u_{I\alpha}=\partial\rhoc/\partial u_{I\alpha}$, $\partial\taut/\partial u_{I\alpha}=\partial\tauc/\partial u_{I\alpha}$ and $\partial V^{\text{ext}}_\tau/\partial u_{I\alpha}$ given by the above with $w_I=\rho_{\text{c},I}$, $\tau_{\text{c},I}$ and $v_{\tau,I}$.
Since the valence density does not depend explicitly on the atomic positions, only the term in $\partial^2V^{\text{ext}}_\tau/\partial u_{I\alpha}\partial u_{J\beta}$ survives in Eq.~\eqref{eq:ext_pot_tau_E2}, and this is non-zero only for $I=J$.

\subsection{Incommensurate displacements}
Consider a displacement pattern $u_{I\alpha}\brac{\vec{R}_l}=\lambda\,\mathrm{e}^{\mathrm{i}\vec{q}\cdot\vec{R}_l}$ of atom $I$ in every unit cell $l$ (we omit the $\lambda^*$ part).
Expanding the sum over cells of an atomic function $w_I\brac{\vec{r}-\vec{R}_l-\vec{\tau}_I}$ to first order in $\lambda$, the first-order response is a Bloch function, $C^{\brac{1}}_{w,\vec{q}}\posr=\mathrm{e}^{\mathrm{i}\vec{q}\cdot\vec{r}}\bar{C}^{\brac{1}}_{w,\vec{q}}\posr$, with the cell-periodic part
\begin{equation}
  \bar{C}^{\brac{1}}_{w,\vec{q}}\posr = -\mathrm{i}\,\Omega^{-1}\sum_{\vec{G}}\brac{\vec{G}+\vec{q}}_\alpha\,w_I\brac{\mod{\vec{G}+\vec{q}}}\,\mathrm{e}^{-\mathrm{i}\brac{\vec{G}+\vec{q}}\cdot\vec{\tau}_I}\mathrm{e}^{\mathrm{i}\vec{G}\cdot\vec{r}}.
  \label{eq:si-core-q}
\end{equation}
This gives $\partial\bar\rho_{\text{c}}/\partial\lambda$, $\partial\bar\tau_{\text{c}}/\partial\lambda$ and $\partial\bar V^{\text{ext}}_{\tau,\vec{q}}/\partial\lambda$ used in Sec.~\ref{sec:incommensurate} and Sec.~\ref{sec:first-order-mgga}.
The only change from the commensurate case is the replacement $\vec{G}\to\vec{G}+\vec{q}$ in the factor and in the argument of the radial form factor, so for $\vec{q}\to\vec{0}$ it reduces to the commensurate derivative.
The explicit second derivative with respect to $\lambda^*$ and $\lambda$ of the same atom is independent of $\vec{q}$ and equals the commensurate second derivative of the previous subsection, since the phases $\mathrm{e}^{\pm\mathrm{i}\vec{q}\cdot\vec{R}_l}$ cancel.

\subsection{Mixed strain-displacement derivatives}
The mixed derivative of the external $\tau$ and XC energies with respect to a strain $\eta_{\alpha\beta}$ and a displacement $u_{I\gamma}$ is obtained from Eq.~\eqref{eq:si-XC-E2} and Eq.~\eqref{eq:si-ext-E2} with $\lambda=\eta_{\alpha\beta}$, $\mu=u_{I\gamma}$.
Differentiating $\partial C_w/\partial u_{I\gamma}$ with respect to strain, using Eq.~\eqref{eq:si-dnabla} for the transformation of $\vec{G}$ (the phase $\vec{G}\cdot\vec{R}_I$ is strain-invariant at fixed reduced coordinates),
\begin{align}
  \frac{\partial^2 C_w}{\partial\eta_{\alpha\beta}\partial u_{I\gamma}} ={}&
  -\mathrm{i}\,\Omega^{-1}\sum_{\vec{G}}\Big[-\kd{\alpha}{\beta}G^\gamma w_I - \tfrac12\brac{\kd{\beta}{\gamma}G^\alpha+\kd{\alpha}{\gamma}G^\beta} w_I \nonumber\\
  &\qquad + G^\gamma w_I'\,q_{\alpha\beta}\Big]\mathrm{e}^{-\mathrm{i}\vec{G}\cdot\brac{\vec{R}_I-\vec{r}}} ,
\end{align}
where the displacement is the Cartesian displacement of the atom in the strained cell.

\section{Electric-field perturbations}\label{sec:si-efield}

For a homogeneous electric field $\mathcal{E}_\alpha$ the perturbation is $\partial\hat{H}/\partial\mathcal{E}_\alpha=r_\alpha$ (the sign depends on the charge convention).
The position operator is ill-defined in a periodic system, and is replaced by the derivative of the cell-periodic states with respect to the wave-vector, via the identity $P_c\,r_\alpha\ket{u_{b\vec{k}}}=\mathrm{i}P_c\ket{\partial_{k_\alpha}u_{b\vec{k}}}$.
The electric-field response therefore requires two Sternheimer equations.
The cell-periodic Hamiltonian at $\vec{k}$ is
\begin{equation}
  \hat{H}_{\vec{k}} = -\half\brac{\nabla+\mathrm{i}\vec{k}}^2 + V_{\text{loc}} + \hat{V}_{\text{nl},\vec{k}} + V_{\text{H}} + V^{\text{XC}}_\rho
  - \half\brac{\nabla+\mathrm{i}\vec{k}}\cdot\mathcal{V}_\tau\brac{\nabla+\mathrm{i}\vec{k}},
\end{equation}
with $\mathcal{V}_\tau=V^{\text{ext}}_\tau+V^{\text{XC}}_\tau$.

\subsection{The $\vec{k}$-derivative Sternheimer equation}
The derivative $\ket{\partial_{k_\alpha}u_{b\vec{k}}}$ is the solution of
\begin{equation}
  P_c\brac{\hat{H}_{\vec{k}}-\epsilon_{b\vec{k}}}P_c\ket{\partial_{k_\alpha}u_{b\vec{k}}} = -P_c\frac{\partial\hat{H}_{\vec{k}}}{\partial k_\alpha}\ket{u_{b\vec{k}}},
  \label{eq:si-kSternheimer}
\end{equation}
with the conduction-band projector $P_c=\mathbb{1}-\sum_{l}^{\text{occ}}\ket{u_{l\vec{k}}}\bra{u_{l\vec{k}}}$, and where
\begin{equation}
  \frac{\partial\hat{H}_{\vec{k}}}{\partial k_\alpha} = -\mathrm{i}\brac{\nabla+\mathrm{i}\vec{k}}^\alpha + \frac{\partial\hat{V}_{\text{nl},\vec{k}}}{\partial k_\alpha}
  - \frac{\mathrm{i}}{2}\sqbrac{\mathcal{V}_\tau\brac{\nabla+\mathrm{i}\vec{k}}^\alpha + \brac{\nabla+\mathrm{i}\vec{k}}^\alpha\mathcal{V}_\tau}.
  \label{eq:si-dHdk}
\end{equation}
The last term is the $\tau$-dependent contribution, and has the plane-wave matrix elements
\begin{equation}
  \mel{\vec{k}+\vec{G}}{\frac{\partial\hat{H}_{\vec{k}}}{\partial k_\alpha}\bigg|_\tau}{\vec{k}+\vec{G}'} = \half\sqbrac{\brac{\vec{k}+\vec{G}}_\alpha+\brac{\vec{k}+\vec{G}'}_\alpha}\widetilde{\mathcal{V}}_\tau\brac{\vec{G}-\vec{G}'}.
\end{equation}
The total derivative of the Hamiltonian with respect to $k_\alpha$ is the sum of the explicit derivative above and the first-order Hartree and XC operators generated by the change of the densities,
\begin{equation}
  \frac{\dd\hat{H}_{\vec{k}}}{\dd k_\alpha} = \frac{\partial\hat{H}_{\vec{k}}}{\partial k_\alpha}
  + V^{\text{H}\brac{k_\alpha}} + \frac{\dd V^{\text{XC}}_\rho}{\dd k_\alpha}
  - \half\brac{\nabla+\mathrm{i}\vec{k}}\cdot\frac{\dd V^{\text{XC}}_\tau}{\dd k_\alpha}\brac{\nabla+\mathrm{i}\vec{k}} .
  \label{eq:si-DHdk}
\end{equation}
Two explicit $\vec{k}$ dependences enter for a meta-GGA: the one in the operator, $\partial\brac{\nabla+\mathrm{i}\vec{k}}^\gamma/\partial k_\alpha=\mathrm{i}\kd{\gamma}{\alpha}$, which is the last term of Eq.~\eqref{eq:si-dHdk}, and the one in the kinetic energy density $\tau$, which is a functional of $\brac{\nabla+\mathrm{i}\vec{k}}u_{b\vec{k}}$, and so changes the first-order $\tau$-dependent potentials.
The first-order densities for the $\vec{k}$-perturbation are
\begin{align}
  \rho^{\brac{k_\alpha}}\posr &= \sum_{b,\vec{k}}w_{\vec{k}}f_{b\vec{k}}\Omega^{-1}\sqbrac{u_{b\vec{k}}^*\,\partial_{k_\alpha}u_{b\vec{k}} + \mathrm{c.c.}},\\
  \tau^{\brac{k_\alpha}}\posr &= \tau^{\brac{k_\alpha}}_{u}\posr + \tau^{\brac{k_\alpha}}_{\text{expl}}\posr, \\
  \tau^{\brac{k_\alpha}}_{u}\posr &= \half\sum_{b,\vec{k}}w_{\vec{k}}f_{b\vec{k}}\Omega^{-1}\Big[\brac{\brac{\nabla+\mathrm{i}\vec{k}}u_{b\vec{k}}}^*\cdot\brac{\nabla+\mathrm{i}\vec{k}}\partial_{k_\alpha}u_{b\vec{k}} + \mathrm{c.c.}\Big],\\
  \tau^{\brac{k_\alpha}}_{\text{expl}}\posr &= \half\sum_{b,\vec{k}}w_{\vec{k}}f_{b\vec{k}}\Omega^{-1}\Big[\brac{\brac{\nabla+\mathrm{i}\vec{k}}u_{b\vec{k}}}^*\cdot\mathrm{i}\,\hat{\vec{e}}_\alpha u_{b\vec{k}} + \mathrm{c.c.}\Big] \nonumber\\
  &= \sum_{b,\vec{k}}w_{\vec{k}}f_{b\vec{k}}\Omega^{-1}\,\mathrm{Im}\sqbrac{u_{b\vec{k}}^*\brac{\nabla+\mathrm{i}\vec{k}}_\alpha u_{b\vec{k}}}.
\end{align}
The explicit part is the (paramagnetic) current density $j_\alpha$ of the ground state, summed over the Brillouin zone.
The corresponding first-order potentials are $\dd V^{\text{XC}}_\rho/\dd k_\alpha=\sum\brac{\partial V^{\text{XC}}_\rho/\partial\rho}\rho^{\brac{k_\alpha}}+\sum\brac{\partial V^{\text{XC}}_\rho/\partial\tau}\tau^{\brac{k_\alpha}}+\dots$ and similarly for $V^{\text{XC}}_\tau$, with the explicit $\tau^{\brac{k_\alpha}}_{\text{expl}}$ contributing to both through the $\tau$-dependence of the functional, as in Eq.~\eqref{eq:mgga_pot_tau_deriv}.

For a ground state with time-reversal symmetry all of these vanish.
Time-reversal symmetry gives $u_{b,-\vec{k}}=u_{b\vec{k}}^*$, and since $\brac{\nabla-\mathrm{i}\vec{k}}u^*=\brac{\brac{\nabla+\mathrm{i}\vec{k}}u}^*$, the $\vec{k}$-resolved densities $\rho_{\vec{k}}=\Omega^{-1}\sum_b f_{b\vec{k}}\mod{u_{b\vec{k}}}^2$ and $\tau_{\vec{k}}=\half\Omega^{-1}\sum_b f_{b\vec{k}}\mod{\brac{\nabla+\mathrm{i}\vec{k}}u_{b\vec{k}}}^2$ satisfy $\rho_{-\vec{k}}=\rho_{\vec{k}}$ and $\tau_{-\vec{k}}=\tau_{\vec{k}}$.
Likewise the explicit term obeys
\begin{equation}
  \mathrm{Im}\sqbrac{u^*_{b,-\vec{k}}\brac{\nabla-\mathrm{i}\vec{k}}_\alpha u_{b,-\vec{k}}} = -\,\mathrm{Im}\sqbrac{u^*_{b\vec{k}}\brac{\nabla+\mathrm{i}\vec{k}}_\alpha u_{b\vec{k}}},
\end{equation}
so that the current density is odd in $\vec{k}$.
Since the $\vec{k}$-point set and weights are symmetric under $\vec{k}\to-\vec{k}$,
\begin{equation}
  \tau^{\brac{k_\alpha}}_{\text{expl}} = 0, \qquad
  \tau^{\brac{k_\alpha}}_{u}+\tau^{\brac{k_\alpha}}_{\text{expl}} = \sum_{\vec{k}}w_{\vec{k}}\,\partial_{k_\alpha}\tau_{\vec{k}} = 0,
  \qquad \rho^{\brac{k_\alpha}} = \sum_{\vec{k}}w_{\vec{k}}\,\partial_{k_\alpha}\rho_{\vec{k}} = 0,
\end{equation}
the last two because the total $\vec{k}$-derivative of an even function is odd, in the gauge where $\partial_{k_\alpha}u_{b\vec{k}}$ is the parallel-transport derivative.
Hence $\tau^{\brac{k_\alpha}}_{u}=0$ as well, and the explicit derivative of the first-order $\tau$-dependent potentials cancels.
The first-order Hartree and XC operators in Eq.~\eqref{eq:si-DHdk} vanish, leaving
\begin{equation}
  \frac{\dd\hat{H}_{\vec{k}}}{\dd k_\alpha}=\frac{\partial\hat{H}_{\vec{k}}}{\partial k_\alpha},
\end{equation}
which still contains the explicit gradient-operator term of Eq.~\eqref{eq:si-dHdk}.
This explicit term is not removed by time-reversal symmetry: it gives the $\tau$ contribution to the band velocity $\partial\epsilon_{b\vec{k}}/\partial k_\alpha=\mel{u_{b\vec{k}}}{\partial\hat{H}_{\vec{k}}/\partial k_\alpha}{u_{b\vec{k}}}$, which is non-zero at generic $\vec{k}$.
Without time-reversal symmetry, for instance in the presence of a magnetic field or with non-collinear magnetism, the current density does not vanish and Eq.~\eqref{eq:si-kSternheimer} acquires a self-consistent response.

\subsection{The electric-field Sternheimer equation}
The first-order wavefunctions for the field are then the solutions of
\begin{equation}
  P_c\brac{\hat{H}_{\vec{k}}-\epsilon_{b\vec{k}}}P_c\ket{u^{\mathcal{E}_\alpha}_{b\vec{k}}} =
  -\mathrm{i}\,P_c\ket{\partial_{k_\alpha}u_{b\vec{k}}}
  - P_c\,\hat{H}^{\brac{1}}_{\text{Hxc},\mathcal{E}_\alpha}\ket{u_{b\vec{k}}},
  \label{eq:si-ESternheimer}
\end{equation}
where $\hat{H}^{\brac{1}}_{\text{Hxc},\mathcal{E}_\alpha}$ is the first-order Hartree and XC operator of Sec.~\ref{sec:first-order-mgga},
\begin{equation}
  \hat{H}^{\brac{1}}_{\text{Hxc},\mathcal{E}_\alpha} = V^{\text{H}\brac{1}} + \frac{\dd V^{\text{XC}}_\rho}{\dd\mathcal{E}_\alpha} - \half\brac{\nabla+\mathrm{i}\vec{k}}\cdot\frac{\dd V^{\text{XC}}_\tau}{\dd\mathcal{E}_\alpha}\brac{\nabla+\mathrm{i}\vec{k}},
\end{equation}
evaluated from the first-order densities $\rho^{\brac{1}}$ and $\tau^{\brac{1}}$ of Eqs.~\eqref{eq:den^1_commen} and \eqref{eq:KED^1_commen} built from $\ket{u^{\mathcal{E}_\alpha}_{b\vec{k}}}$, with $\nabla\to\nabla+\mathrm{i}\vec{k}$ in $\tau^{\brac{1}}$.
Equation~\eqref{eq:si-ESternheimer} must be solved self-consistently.
The core densities and $V^{\text{ext}}_\tau$ do not depend explicitly on the field, so $\partial\rhoc/\partial\mathcal{E}_\alpha=\partial\tauc/\partial\mathcal{E}_\alpha=0$ in Eq.~\eqref{eq:total_density_derivs}.
The mixed derivatives with respect to a field and an atomic displacement combine $\ket{\partial_{k_\alpha}u}$ and $\ket{u^{\mathcal{E}_\alpha}}$ with the explicit derivative $\partial\hat{H}/\partial u_{I\gamma}$, which contains $\partial V^{\text{ext}}_\tau/\partial u_{I\gamma}$ of Sec.~\ref{sec:si-displacement}.
\subsection{Mixed strain--electric-field derivatives}
The mixed second derivative with respect to an electric field and a strain, which gives the piezoelectric tensor, is given by Eq.~(16) of Hamann \textit{et al.}\ \cite{DFPT_Strain}, in terms of the first-order wavefunctions $\ket{\partial_{k_\alpha}u_{b\vec{k}}}$ of Eq.~\eqref{eq:si-kSternheimer} and the strain response $\ket{u^{\eta_{\beta\gamma}}_{b\vec{k}}}$ only.
It contains no frozen-wavefunction terms, so a meta-GGA introduces no additional terms beyond those already present in $\ket{\partial_{k_\alpha}u}$, through Eq.~\eqref{eq:si-dHdk}, and in $\ket{u^{\eta}}$, through Secs.~\ref{sec:si-strain-operators} and \ref{sec:si-strain-energy}.
We have verified this against finite differences of the polarisation of the strained cell.
As in Ref.~\cite{Strains_efield_atoms_DFPT}, the derivative obtained from the first-order wavefunctions is the proper piezoelectric tensor, which differs from the improper tensor obtained by differentiating the polarisation of the strained cell directly; the two are related by their Eq.~(A9), which must be applied when comparing with finite differences.

The electric-field expressions of this section were validated in the implementation by comparing the Born effective charges with finite differences, in addition to the piezoelectric tensor above.
Finite electric fields are not available for periodic systems in \textsc{castep}, so the field response is verified through the Born effective charges and piezoelectric constants, which are compared between DFPT and finite differences in the main text.

\section{Spin-polarised systems}\label{sec:si-spin}

For a spin-polarised system the XC energy density depends on the spin densities, the gradients of the spin densities and of the total density, and the spin-resolved kinetic energy densities,
\begin{equation}
  f^{\text{XC}}\brac{\rho_{\text{t},\uparrow},\,\rho_{\text{t},\downarrow},\,\mod{\nabla\rho_{\text{t},\uparrow}},\,\mod{\nabla\rho_{\text{t},\downarrow}},\,\mod{\nabla\rhot},\,\tau_{\text{t},\uparrow},\,\tau_{\text{t},\downarrow}},
\end{equation}
where $\rho_{\text{t},s}=\rho_s+\rho_{\text{c},s}$ and $\tau_{\text{t},s}=\tau_s+\tau_{\text{c},s}$ are the total spin densities for spin $s\in\curbrac{\uparrow,\downarrow}$ (the valence densities being those of Eqs.~\eqref{eq:rho_val-define}--\eqref{eq:tau_val-define} summed over the states of spin $s$ with $f_{b\vec{k}}=1$), and $\rhot=\rho_{\text{t},\uparrow}+\rho_{\text{t},\downarrow}$.
This is the set of variables obtained from the more usual $\sigma_{ss'}=\nabla\rho_{\text{t},s}\cdot\nabla\rho_{\text{t},s'}$ via $\sigma_{\uparrow\downarrow}=\half\brac{\mod{\nabla\rhot}^2-\sigma_{\uparrow\uparrow}-\sigma_{\downarrow\downarrow}}$; derivatives with respect to either set are related by the chain rule, so that Libxc \cite{LibXC} output can be converted.
In the implementation the core densities are divided equally between the spin channels, $\rho_{\text{c},\uparrow}=\rho_{\text{c},\downarrow}=\half\rhoc$ and $\tau_{\text{c},\uparrow}=\tau_{\text{c},\downarrow}=\half\tauc$, so that the explicit derivatives of the spin-resolved core densities are one half of those of Sec.~\ref{sec:si-strain-densities} and Sec.~\ref{sec:si-displacement}.
We write
\begin{equation}
  \vec{n}_s = \frac{\nabla\rho_{\text{t},s}}{\mod{\nabla\rho_{\text{t},s}}},\qquad
  \vec{n} = \frac{\nabla\rhot}{\mod{\nabla\rhot}} .
\end{equation}
The XC potential operator for spin $s$ is $\hat{V}^{\text{XC}}_s=V^{\text{XC}}_{\rho,s}-\half\nabla\cdot V^{\text{XC}}_{\tau,s}\nabla$ with the local potentials
\begin{align}
  V^{\text{XC}}_{\rho,s} &= \frac{\partial f^{\text{XC}}}{\partial\rho_{\text{t},s}}
  - \nabla^\nu\brac{\frac{\partial f^{\text{XC}}}{\partial\mod{\nabla\rho_{\text{t},s}}}\,n_s^\nu + \frac{\partial f^{\text{XC}}}{\partial\mod{\nabla\rhot}}\,n^\nu},
  \label{eq:si-spin-Vrho}\\
  V^{\text{XC}}_{\tau,s} &= \frac{\partial f^{\text{XC}}}{\partial\tau_{\text{t},s}} .
  \label{eq:si-spin-Vtau}
\end{align}
The first-order potentials require the full derivatives of the seven arguments of $f^{\text{XC}}$.
For the spin densities and kinetic energy densities these are $\dd\rho_{\text{t},s}/\dd\lambda$ and $\dd\tau_{\text{t},s}/\dd\lambda$, constructed as in Eqs.~\eqref{eq:den^1_commen}--\eqref{eq:total_density_derivs} from the states of spin $s$.
For the gradient magnitudes,
\begin{align}
  \frac{\dd\mod{\nabla\rho_{\text{t},s}}}{\dd\lambda} &= n_s^\zeta\,\frac{\dd\brac{\nabla^\zeta\rho_{\text{t},s}}}{\dd\lambda},\qquad
  \frac{\dd\mod{\nabla\rhot}}{\dd\lambda} = n^\zeta\brac{\frac{\dd\brac{\nabla^\zeta\rho_{\text{t},\uparrow}}}{\dd\lambda}+\frac{\dd\brac{\nabla^\zeta\rho_{\text{t},\downarrow}}}{\dd\lambda}},
\end{align}
with $\dd\brac{\nabla^\zeta\rho_{\text{t},s}}/\dd\lambda=\nabla^\zeta\brac{\dd\rho_{\text{t},s}/\dd\lambda}$ for perturbations that do not change the gradient operator.
We define the chain-rule operator $\mathcal{D}_\lambda$, which gives the change of any function $F$ of the seven arguments of $f^{\text{XC}}$ under the perturbation,
\begin{align}
  \mathcal{D}_\lambda F = {}&
  \frac{\partial F}{\partial\rho_{\text{t},\uparrow}}\frac{\dd\rho_{\text{t},\uparrow}}{\dd\lambda} +
  \frac{\partial F}{\partial\rho_{\text{t},\downarrow}}\frac{\dd\rho_{\text{t},\downarrow}}{\dd\lambda} +
  \frac{\partial F}{\partial\mod{\nabla\rho_{\text{t},\uparrow}}}\frac{\dd\mod{\nabla\rho_{\text{t},\uparrow}}}{\dd\lambda} +
  \frac{\partial F}{\partial\mod{\nabla\rho_{\text{t},\downarrow}}}\frac{\dd\mod{\nabla\rho_{\text{t},\downarrow}}}{\dd\lambda} \nonumber\\
  & +
  \frac{\partial F}{\partial\mod{\nabla\rhot}}\frac{\dd\mod{\nabla\rhot}}{\dd\lambda} +
  \frac{\partial F}{\partial\tau_{\text{t},\uparrow}}\frac{\dd\tau_{\text{t},\uparrow}}{\dd\lambda} +
  \frac{\partial F}{\partial\tau_{\text{t},\downarrow}}\frac{\dd\tau_{\text{t},\downarrow}}{\dd\lambda}.
  \label{eq:si-spin-D}
\end{align}
Acting on the first derivatives of $f^{\text{XC}}$, $\mathcal{D}_\lambda$ generates every second derivative of $f^{\text{XC}}$ that appears.
The first-order local potentials are then
\begin{align}
  \frac{\dd V^{\text{XC}}_{\rho,s}}{\dd\lambda} = {}&
  \mathcal{D}_\lambda\brac{\frac{\partial f^{\text{XC}}}{\partial\rho_{\text{t},s}}}
  - \nabla^\nu\Bigg[
  \mathcal{D}_\lambda\brac{\frac{\partial f^{\text{XC}}}{\partial\mod{\nabla\rho_{\text{t},s}}}}n_s^\nu \nonumber\\
  &\qquad + \frac{\partial f^{\text{XC}}}{\partial\mod{\nabla\rho_{\text{t},s}}}\frac{1}{\mod{\nabla\rho_{\text{t},s}}}\brac{\frac{\dd\brac{\nabla^\nu\rho_{\text{t},s}}}{\dd\lambda}-n_s^\nu n_s^\zeta\frac{\dd\brac{\nabla^\zeta\rho_{\text{t},s}}}{\dd\lambda}} \nonumber\\
  &\qquad + \mathcal{D}_\lambda\brac{\frac{\partial f^{\text{XC}}}{\partial\mod{\nabla\rhot}}}n^\nu \nonumber\\
  &\qquad + \frac{\partial f^{\text{XC}}}{\partial\mod{\nabla\rhot}}\frac{1}{\mod{\nabla\rhot}}\brac{\frac{\dd\brac{\nabla^\nu\rhot}}{\dd\lambda}-n^\nu n^\zeta\frac{\dd\brac{\nabla^\zeta\rhot}}{\dd\lambda}}
  \Bigg],
  \label{eq:si-spin-dVrho}\\
  \frac{\dd V^{\text{XC}}_{\tau,s}}{\dd\lambda} = {}& \mathcal{D}_\lambda\brac{\frac{\partial f^{\text{XC}}}{\partial\tau_{\text{t},s}}} .
  \label{eq:si-spin-dVtau}
\end{align}
In the spin-degenerate limit these reduce to Eqs.~\eqref{eq:mgga_pot_rho_deriv} and \eqref{eq:mgga_pot_tau_deriv}: the terms in the three gradient arguments, $\mod{\nabla\rho_{\text{t},\uparrow}}$, $\mod{\nabla\rho_{\text{t},\downarrow}}$ and $\mod{\nabla\rhot}$, together carry the $\partial^2f^{\text{XC}}/\partial\mod{\nabla\rho}^2$ and $-\brac{\partial f^{\text{XC}}/\partial\mod{\nabla\rho}}/\mod{\nabla\rho}$ contributions of Eq.~\eqref{eq:mgga_pot_rho_deriv}. For a spin-scaled exchange functional, which depends on $\mod{\nabla\rho_{\text{t},\uparrow}}$ and $\mod{\nabla\rho_{\text{t},\downarrow}}$ but not on $\mod{\nabla\rhot}$, these contributions come entirely from the spin-resolved gradient terms.
For a perturbation that changes the gradient operator, Eq.~\eqref{eq:si-spin-dVrho} acquires the term
\begin{equation}
  -\brac{\frac{\partial\nabla^\nu}{\partial\lambda}}\sqbrac{\frac{\partial f^{\text{XC}}}{\partial\mod{\nabla\rho_{\text{t},s}}}n_s^\nu+\frac{\partial f^{\text{XC}}}{\partial\mod{\nabla\rhot}}n^\nu},
\end{equation}
and the gradients of the densities are differentiated as in Eq.~\eqref{eq:si-dgradrho}.

The first-order Hamiltonian of each spin channel is built from the same Sternheimer equations as in the main text, with $\hat{V}^{\text{XC}}_s$ in place of $\hat{V}^{\text{XC}}$, with
\begin{equation}
  \frac{\dd\hat{V}^{\text{XC}}_s}{\dd\lambda} = \frac{\dd V^{\text{XC}}_{\rho,s}}{\dd\lambda} - \half\nabla\cdot\brac{\frac{\dd V^{\text{XC}}_{\tau,s}}{\dd\lambda}\nabla}
\end{equation}
for perturbations that do not change the gradient operator, and the first-order Hartree potential is the same for both channels.
For a perturbation that does not change the cell, the second derivative of the XC energy is
\begin{equation}
  \frac{\partial^2 E^{\text{XC}}}{\partial\lambda\partial\mu} =
  \frac{\Omega}{N_{\text{p}}}\sum_i^{N_{\text{p}}}\sum_s\bigg[
  V^{\text{XC}}_{\rho,s}\frac{\partial^2\rho_{\text{t},s}}{\partial\lambda\partial\mu} +
  V^{\text{XC}}_{\tau,s}\frac{\partial^2\tau_{\text{t},s}}{\partial\lambda\partial\mu} +
  \frac{\partial V^{\text{XC}}_{\rho,s}}{\partial\mu}\frac{\partial\rho_{\text{t},s}}{\partial\lambda} +
  \frac{\partial V^{\text{XC}}_{\tau,s}}{\partial\mu}\frac{\partial\tau_{\text{t},s}}{\partial\lambda}
  \bigg],
\end{equation}
in place of Eq.~\eqref{eq:XC_mgga_E2_generic}, with $\partial V^{\text{XC}}_{\rho,s}/\partial\mu$ and $\partial V^{\text{XC}}_{\tau,s}/\partial\mu$ given by Eqs.~\eqref{eq:si-spin-dVrho} and \eqref{eq:si-spin-dVtau} with the full derivatives replaced by explicit ones.
For incommensurate perturbations the replacements $\nabla\to\nabla+\mathrm{i}\vec{q}$ of Sec.~\ref{sec:first-order-mgga} apply to each spin channel.

\section{Regularisation where the density gradient vanishes}\label{sec:si-gradreg}
The first-order potential, Eq.~\eqref{eq:mgga_pot_rho_deriv}, contains terms in $1/\mod{\nabla\rhot}$ and $1/\mod{\nabla\rhot}^3$, which are individually ill-conditioned where $\mod{\nabla\rhot}\to0$, although their combination is regular.
In the implementation the magnitude of the gradient is replaced by
\begin{equation}
  \mod{\nabla\rhot} \;\to\; \mod{\nabla\rhot}\,\tanh^2\!\brac{\frac{\mod{\nabla\rhot}}{g_0}}, \qquad g_0=10^{-12}~\text{a.u.},
  \label{eq:si-gradreg}
\end{equation}
which leaves $\mod{\nabla\rhot}$ unchanged to machine precision wherever it exceeds a few times $10^{-11}$, and takes it smoothly to zero, as $\mod{\nabla\rhot}^3/g_0^2$, where the gradient vanishes.

\section{Numerical check of the strain expressions}\label{sec:si-validation}
We checked the strain derivatives of the XC energy, and the relation between conventions in Eq.~\eqref{eq:si-convention}, numerically with the rSCAN functional \cite{RSCAN} in a triclinic cell.
The wavefunctions were the random initial guess, held fixed under strain, so that the check isolates the explicit strain dependence of $\rho$, $\nabla\rho$, $\tau$, $\Omega$ and the gradient operator.
The analytic second derivatives were compared both with finite differences of the analytic stress and with finite differences of the energy, using finite-difference formulae of several orders, on real-space grids of various sizes, and agree to within $10^{-10}$~eV on sufficiently fine grids.

\section{Additional verification data: wurtzite AlN}\label{sec:si-aln-frozen}
Table~\ref{tab:si-aln-gamma} gives the zone-centre phonon frequencies of wurtzite AlN from DFPT and finite displacement, summarised in the main text by the largest disagreement of $0.12$~cm$^{-1}$.

\begin{table}
\centering
\small
\setlength{\tabcolsep}{4pt}
\begin{tabular}{@{}llrrrrrr@{}}
\toprule
 & & Mode 1 & Mode 2 & Mode 3 & Mode 4 & Mode 5 & Mode 6 \\ \midrule
PBE    & DFPT  & 235.42 & 535.88 & 602.66 & 643.43 & 655.35 & 707.93 \\
       & FD    & 235.48 & 535.88 & 602.70 & 643.50 & 655.42 & 708.01 \\
       & Diff. & $-0.06$ & $\phantom{-}0.00$ & $-0.04$ & $-0.07$ & $-0.07$ & $-0.08$ \\ \midrule
r2SCAN & DFPT  & 248.80 & 559.03 & 628.90 & 671.18 & 683.58 & 743.19 \\
       & FD    & 248.83 & 559.12 & 629.02 & 671.25 & 683.64 & 743.24 \\
       & Diff. & $-0.03$ & $-0.09$ & $-0.12$ & $-0.07$ & $-0.06$ & $-0.05$ \\ \bottomrule
\end{tabular}
\caption{Zone-centre phonon frequencies (cm$^{-1}$) of wurtzite AlN from DFPT and finite displacement (FD) with PBE and r2SCAN; Diff.\ is DFPT $-$ FD. The frequencies are compared without the non-analytic (LO--TO) term; degenerate modes are listed once. The modes are numbered in order of increasing frequency.}
\label{tab:si-aln-gamma}
\end{table}

Table~\ref{tab:si-aln-frozen} gives the frozen-ion elastic constants $C^{ij}$ and frozen-ion piezoelectric constants $e^{ij}$ of wurtzite AlN from DFPT and finite strain, to complement the relaxed-ion values of Table~\ref{tab:AlN_cij_dfpt_vs_fd} of the main text.
For both functionals the elastic constants agree to within $0.09$~GPa and the piezoelectric constants to within $0.004$~C$/\text{m}^{2}$.

\begin{table}
\centering
\small
\setlength{\tabcolsep}{4pt}
\begin{tabular}{@{}llrrrrrrrrr@{}}
\toprule
 & & $C^{11}$ & $C^{12}$ & $C^{31}$ & $C^{33}$ & $C^{44}$ & $C^{66}$ & $e^{15}$ & $e^{31}$ & $e^{33}$ \\ \midrule
PBE & DFPT & 437.05 & 93.81 & 58.96 & 435.52 & 123.90 & 171.62 & 0.3366 & 0.2652 & $-$0.4198 \\
 & FD & 437.09 & 93.83 & 59.03 & 435.61 & 123.90 & 171.63 & 0.3361 & 0.2650 & $-$0.4235 \\
 & Diff. & $-$0.04 & $-$0.03 & $-$0.08 & $-$0.08 & $+$0.00 & $-$0.01 & $+$0.0006 & $+$0.0002 & $+$0.0037 \\
\midrule
r2SCAN & DFPT & 478.90 & 102.00 & 63.22 & 476.42 & 136.73 & 188.45 & 0.3299 & 0.2538 & $-$0.3938 \\
 & FD & 478.92 & 101.93 & 63.24 & 476.43 & 136.74 & 188.49 & 0.3292 & 0.2537 & $-$0.3970 \\
 & Diff. & $-$0.02 & $+$0.07 & $-$0.02 & $-$0.01 & $-$0.01 & $-$0.04 & $+$0.0007 & $+$0.0001 & $+$0.0032 \\
\bottomrule
\end{tabular}
\caption{Frozen-ion elastic constants (GPa) and frozen-ion piezoelectric constants (C$/\text{m}^{2}$) of wurtzite AlN from DFPT and finite strain (FD) with PBE and r2SCAN; Diff.\ is DFPT $-$ FD.}
\label{tab:si-aln-frozen}
\end{table}

\subsection{Precision of the finite-strain reference}\label{sec:si-aln-fdnoise}
With the default finite-strain settings (fractional strain $\delta=10^{-3}$ and an SCF convergence criterion on the total energy only), the PBE relaxed-ion $C^{11}$, $C^{12}$ and $C^{66}$ of AlN differ from DFPT by $0.7$~GPa (Table~\ref{tab:AlN_cij_dfpt_vs_fd} of the main text), while the frozen-ion constants agree to within $0.09$~GPa and the r2SCAN relaxed-ion constants to within $0.09$~GPa.
The difference is therefore confined to the relaxed-ion correction, which combines the $\Gamma$-point force constants with the force-response internal-strain tensor $\Lambda$.
The force constants from DFPT and finite displacement agree to within $0.09$~cm$^{-1}$ in the frequencies, too little to account for it, but one component of $\Lambda$ does: the in-plane force on N under in-plane strain, $\Lambda^{yxx}_{\text{N}}$, is $-10.112$~eV$/\Ang$ from DFPT and $-10.202$~eV$/\Ang$ from finite strain, a difference of $0.9\%$, while every other component agrees to within $0.012$~eV$/\Ang$.

Table~\ref{tab:si-aln-fdnoise} lists the finite-strain calculations made to identify the cause.
Increasing the XC grid scale from $2$ to $3$, or keeping rather than removing the mean force on the ions in the strained cells, changes $\Lambda$ by less than $10^{-3}$~eV$/\Ang$ and leaves the difference unchanged.
Changing the strain amplitude does change it, as expected for an error that comes from noise in the forces: for the five-point formula used, a random error $\sigma_F$ in the forces gives an error of roughly $\sigma_F/\delta$ in $\Lambda$, so the $0.09$~eV$/\Ang$ difference at $\delta=10^{-3}$ corresponds to force errors of order $10^{-4}$~eV$/\Ang$.
At $\delta=5\times10^{-4}$ the frozen-ion constants also deviate, by up to $1.1$~GPa, while at $\delta=5\times10^{-3}$ the finite-strain $\Lambda^{yxx}_{\text{N}}$ agrees with DFPT to within $0.002$~eV$/\Ang$ and every relaxed-ion elastic constant to within $0.035$~GPa.
Keeping the default $\delta=10^{-3}$ but converging the forces in each strained cell to $10^{-6}$~eV$/\Ang$ removes the difference in the same way: the PBE relaxed-ion constants then agree with DFPT to within $0.03$~GPa and the r2SCAN ones to within $0.07$~GPa, and the frozen-ion constants to within $0.008$~GPa for both functionals.
These are the bracketed values in Table~\ref{tab:AlN_cij_dfpt_vs_fd} of the main text.

The remaining differences are therefore set by the precision of the finite-difference reference, not by the DFPT implementation.
The one exception is $e^{33}$, for which DFPT exceeds finite strain by $0.0029$--$0.0041$~C$/\text{m}^{2}$ ($0.3\%$) with both functionals in the converged calculations ($\delta=5\times10^{-3}$, or forces converged to $10^{-6}$~eV$/\Ang$), in the frozen-ion as well as the relaxed-ion term; since it does not decrease as the forces are converged, this small offset does not come from noise in the forces.

\begin{table*}
\centering
\setlength{\tabcolsep}{4pt}
\resizebox{\textwidth}{!}{%
\begin{tabular}{@{}lllrrrrrrrr@{}}
\toprule
 & $\delta$ & Variant & $\Lambda^{yxx}_{\text{N}}$ (FD) & $\Delta\Lambda^{yxx}_{\text{N}}$ & $\Delta C^{11}$ & $\Delta C^{12}$ & $\Delta C^{66}$ & $\max|\Delta C|$ & $\max|\Delta C_{\text{f}}|$ & $\Delta e^{33}$ \\ \midrule
PBE    & $10^{-3}$          & default                    & $-10.202$ & $\phantom{-}0.089$ & $\phantom{-}0.68$ & $-0.71$ & $\phantom{-}0.69$ & 0.71 & 0.08 & 0.0051 \\
       & $10^{-3}$          & XC grid scale 3            & $-10.202$ & $\phantom{-}0.089$ & $\phantom{-}0.68$ & $-0.71$ & $\phantom{-}0.69$ & 0.71 & 0.08 & 0.0052 \\
       & $10^{-3}$          & mean force kept            & $-10.202$ & $\phantom{-}0.089$ & $\phantom{-}0.68$ & $-0.71$ & $\phantom{-}0.69$ & 0.71 & 0.08 & 0.0051 \\
       & $5\times10^{-4}$   & default                    & $-10.194$ & $\phantom{-}0.082$ & $\phantom{-}1.60$ & $\phantom{-}0.35$ & $\phantom{-}0.63$ & 1.60 & 1.08 & 0.0086 \\
       & $2\times10^{-3}$   & default                    & $-10.131$ & $\phantom{-}0.019$ & $\phantom{-}0.10$ & $-0.17$ & $\phantom{-}0.14$ & 0.17 & 0.04 & 0.0034 \\
       & $5\times10^{-3}$   & default                    & $-10.114$ & $\phantom{-}0.002$ & $\phantom{-}0.01$ & $\phantom{-}0.00$ & $\phantom{-}0.00$ & 0.03 & 0.02 & 0.0039 \\
       & $10^{-3}$          & forces to $10^{-6}$~eV$/\Ang$ & $-10.112$ & $-0.001$ & $-0.03$ & $\phantom{-}0.01$ & $-0.02$ & 0.03 & 0.01 & 0.0041 \\ \midrule
r2SCAN & $10^{-3}$          & default                    & $-10.859$ & $\phantom{-}0.004$ & $-0.09$ & $-0.05$ & $-0.02$ & 0.09 & 0.07 & 0.0031 \\
       & $5\times10^{-3}$   & default                    & $-10.856$ & $\phantom{-}0.001$ & $-0.03$ & $-0.02$ & $-0.01$ & 0.10 & 0.01 & 0.0029 \\
       & $10^{-3}$          & forces to $10^{-6}$~eV$/\Ang$ & $-10.856$ & $\phantom{-}0.000$ & $-0.04$ & $-0.03$ & $\phantom{-}0.00$ & 0.07 & 0.01 & 0.0031 \\ \bottomrule
\end{tabular}%
}
\caption{Finite-strain calculations of wurtzite AlN with different settings, compared with DFPT. $\delta$ is the fractional strain amplitude; ``default'' uses an SCF convergence criterion on the total energy only, XC grid scale $2$ (PBE) or $3$ (r2SCAN), and removes the mean force on the ions. $\Lambda^{yxx}_{\text{N}}$ is the in-plane internal-strain component of N (eV$/\Ang$); DFPT gives $-10.112$ (PBE) and $-10.855$ (r2SCAN). $\Delta$ is DFPT $-$ FD for $\Lambda^{yxx}_{\text{N}}$, the relaxed-ion elastic constants (GPa) and the relaxed-ion $e^{33}$ (C$/\text{m}^{2}$); $\max|\Delta C|$ and $\max|\Delta C_{\text{f}}|$ are the largest differences over $C^{11}$, $C^{12}$, $C^{31}$, $C^{33}$, $C^{44}$ and $C^{66}$ for the relaxed-ion and frozen-ion constants (GPa). The XC-grid-scale-3 calculation is compared with a DFPT calculation at the same XC grid scale.}
\label{tab:si-aln-fdnoise}
\end{table*}

\section{Additional verification data: silicon phonons at non-zero wave-vector}\label{sec:si-si-phonon}
Table~\ref{tab:si-si-phonon} gives the phonon frequencies of silicon at $\Gamma$ and at the zone-boundary points X and L of the $4\times4\times4$ $\Gamma$-centred $\vec{q}$-grid, from DFPT and from finite displacement in non-diagonal supercells, summarised in Sec.~\ref{sec:verif-incomm} of the main text.

\begin{table}
\centering
\small
\setlength{\tabcolsep}{3pt}
\begin{tabular}{@{}llrrrrrrrr@{}}
\toprule
 & & $\Gamma$, opt. & X, 1 & X, 2 & X, 3 & L, 1 & L, 2 & L, 3 & L, 4 \\ \midrule
PBE    & DFPT  & 504.05 & 147.24 & 401.30 & 447.52 & 111.81 & 370.95 & 399.90 & 478.06 \\
       & FD    & 504.17 & 148.00 & 401.13 & 447.94 & 111.91 & 370.94 & 400.01 & 478.11 \\
       & Diff. & $-0.12$ & $-0.76$ & $+0.16$ & $-0.42$ & $-0.10$ & $+0.01$ & $-0.11$ & $-0.05$ \\ \midrule
r2SCAN & DFPT  & 519.93 & 157.96 & 417.37 & 462.52 & 118.60 & 385.76 & 415.15 & 493.87 \\
       & FD    & 519.99 & 158.15 & 417.40 & 462.45 & 118.86 & 385.63 & 415.11 & 493.97 \\
       & Diff. & $-0.07$ & $-0.19$ & $-0.03$ & $+0.06$ & $-0.26$ & $+0.13$ & $+0.04$ & $-0.10$ \\ \bottomrule
\end{tabular}
\caption{Phonon frequencies (cm$^{-1}$) of silicon from DFPT and finite displacement (FD) in non-diagonal supercells, at $\Gamma$ and at the X and L points of the $4\times4\times4$ $\Gamma$-centred $\vec{q}$-grid, with each functional at its relaxed lattice parameter; Diff.\ is DFPT $-$ FD (finite-displacement step $0.001$~\AA). Degenerate modes are listed once.}
\label{tab:si-si-phonon}
\end{table}

\section{Additional application: tetragonal BaTiO$_3$}\label{sec:si-btotet}
The tetragonal $P4mm$ phase of BaTiO$_3$ is the more commonly found phase at room temperature, but at the geometries relaxed with PBE and r2SCAN it is dynamically unstable.
It is therefore a test of how the response calculations behave when the dynamical matrix has negative eigenvalues, and the quantities that depend on its inverse are not all well defined.
The calculation settings are those of Sec.~\ref{sec:comp-details} of the main text, with an $11\times11\times10$ Monkhorst-Pack $\vec{k}$-point grid.
The relaxed lattice parameters are $a=3.9896$, $c=4.2089$~\AA\ ($c/a=1.055$) with PBE, and $a=3.9734$, $c=4.1178$~\AA\ ($c/a=1.036$) with r2SCAN.

\subsection{Phonons}
\begin{figure}
\centering
\includegraphics[width=\columnwidth]{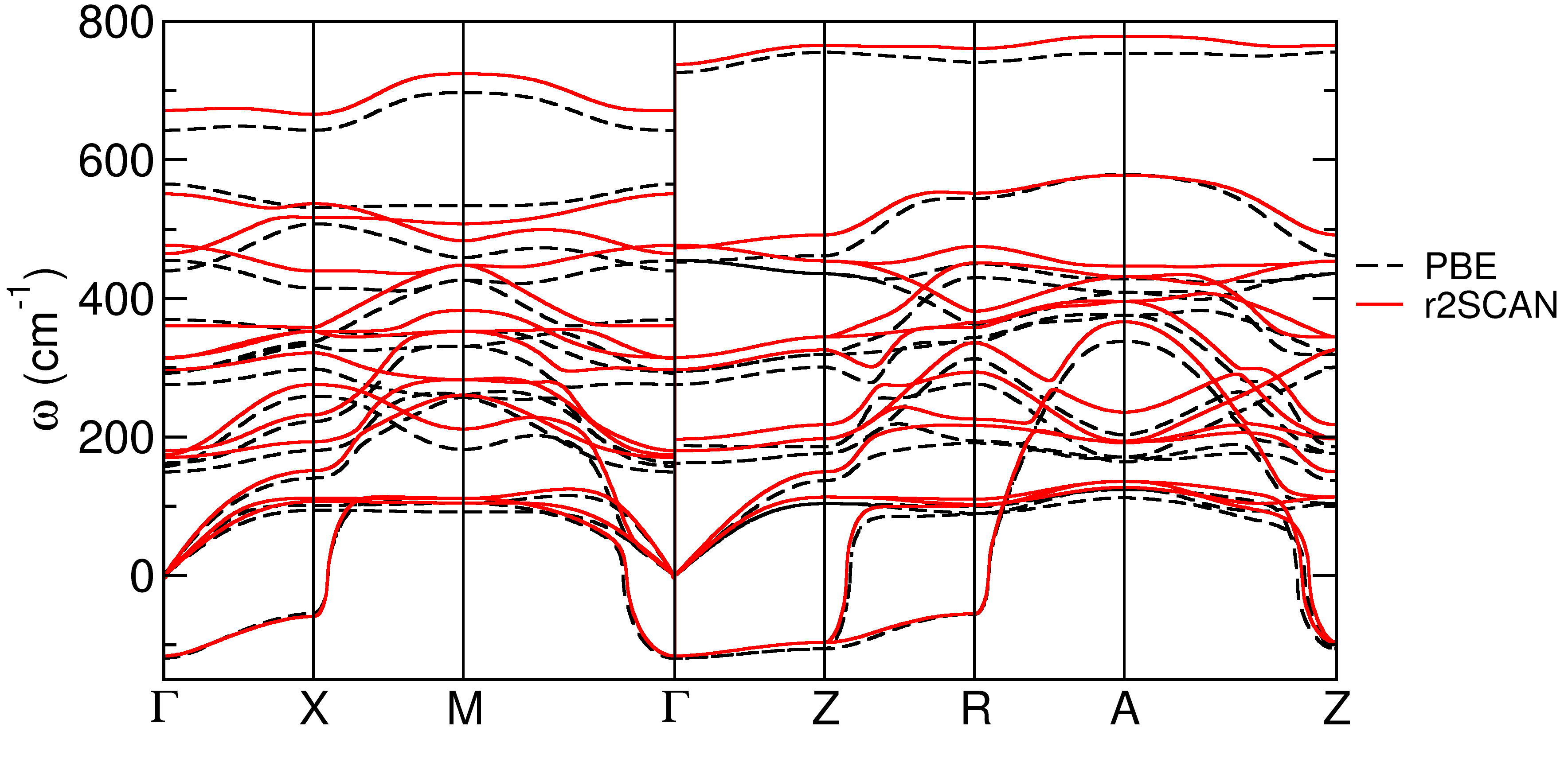}
\caption{Phonon dispersion of tetragonal $P4mm$ BaTiO$_3$ with PBE (black dashed) and r2SCAN (red), each at its own relaxed structure, interpolated from DFPT on a $4\times4\times4$ $\Gamma$-centred $\vec{q}$-grid and plotted along the high-symmetry path of the tetragonal Brillouin zone. Imaginary frequencies are plotted as negative values.}
\label{fig:si-btotet-disp}
\end{figure}

Figure~\ref{fig:si-btotet-disp} shows the phonon dispersion from DFPT on a $4\times4\times4$ $\Gamma$-centred $\vec{q}$-grid.
With both functionals the instability is chain-like: two imaginary modes, the $E$ pair with polarisation perpendicular to $c$, at $\Gamma$ and along $\Gamma$--Z ($119i$~cm$^{-1}$ at $\Gamma$ with PBE and $116i$~cm$^{-1}$ with r2SCAN), and one imaginary mode wherever $q_x=0$ or $q_y=0$ ($55i$ to $83i$~cm$^{-1}$ at the non-zero wave-vectors of the grid, with both functionals, joining the $E$ pair at $\Gamma$), which is nearly flat along Z--R.
The modes are stable wherever both in-plane components of $\vec{q}$ are non-zero.
r2SCAN barely changes the instability, and stiffens the stable modes by $5$--$15$~cm$^{-1}$.

\subsection{Dielectric, elastic and piezoelectric responses}
The ionic contribution to a response involves the inverse of the dynamical matrix, so it is not defined at this saddle point for exactly those components that couple to an unstable mode; \textsc{castep} reports these components as infinite.
Here the unstable $E$ mode is polarised in the $xy$ plane, so $\varepsilon_0^{xx}$ and the static polarisability are infinite, as are the relaxed-ion $C^{44}$ and $e^{15}$, which are the components for which a shear strain drives a displacement of this mode.
The remaining components do not couple to the unstable mode and are finite (Tables~\ref{tab:si-btotet-diel} and~\ref{tab:si-btotet-cij}); they are the response of this saddle-point structure, and are strongly affected by the soft polar modes, with a large ionic softening of $C^{33}$ and enhancement of $e^{33}$ relative to the frozen-ion values.
The clamped-ion quantities ($\varepsilon_\infty$, $Z^*$, and the frozen-ion $C^{ij}$ and $e^{ij}$) are unaffected by the instability.

\begin{table}
\centering
\begin{tabular}{@{}lrrrrrr@{}}
\toprule
 & $\varepsilon_\infty^{xx}$ & $\varepsilon_\infty^{zz}$ & $\varepsilon_0^{xx}$ & $\varepsilon_0^{zz}$ & $Z^{*}_{\text{Ti}}$ $xx$ & $Z^{*}_{\text{Ti}}$ $zz$ \\ \midrule
PBE    & 6.05 & 5.10 & $\infty$ & 19.87 & 6.77 & 4.86 \\
r2SCAN & 5.58 & 4.92 & $\infty$ & 20.26 & 6.72 & 5.26 \\ \bottomrule
\end{tabular}
\caption{Dielectric constants and Ti Born effective charge of tetragonal $P4mm$ BaTiO$_3$, with $z$ along $c$. The static permittivity $\varepsilon_0^{xx}=\varepsilon_0^{yy}$ is not defined because of the unstable $E$ mode, and is reported by \textsc{castep} as infinite.}
\label{tab:si-btotet-diel}
\end{table}

\begin{table}
\centering
\small
\setlength{\tabcolsep}{4pt}
\begin{tabular}{@{}llrrrrrrrrr@{}}
\toprule
 & & $C^{11}$ & $C^{12}$ & $C^{13}$ & $C^{33}$ & $C^{44}$ & $C^{66}$ & $e^{15}$ & $e^{31}$ & $e^{33}$ \\ \midrule
PBE    & Frozen-ion  & 270.48 & 101.71 & 96.35 & 260.03 & 102.48 & 116.82 & $\phantom{-}0.225$ & 0.280 & $-0.479$ \\
       & Relaxed-ion & 259.26 & 106.39 & 76.67 & 83.20  & $\infty$ & 116.82 & $\infty$ & 0.571 & 3.217 \\ \midrule
r2SCAN & Frozen-ion  & 304.70 & 113.59 & 108.60 & 298.93 & 120.65 & 132.45 & $\phantom{-}0.177$ & 0.250 & $-0.429$ \\
       & Relaxed-ion & 295.46 & 116.71 & 88.70  & 120.87 & $\infty$ & 132.45 & $\infty$ & 0.570 & 3.578 \\ \bottomrule
\end{tabular}
\caption{Elastic constants $C^{ij}$ (GPa) and piezoelectric constants $e^{ij}$ (C$/\text{m}^{2}$) of tetragonal $P4mm$ BaTiO$_3$ from DFPT, frozen-ion and relaxed-ion. The relaxed-ion $C^{44}$ and $e^{15}$ are not defined because of the unstable $E$ mode, and are reported by \textsc{castep} as infinite.}
\label{tab:si-btotet-cij}
\end{table}

\bibliographystyle{apsrev4-2}
\bibliography{library}